\documentclass[aps,prb,reprint,floatfix,raggedbottom,amsmath,amssymb,longbibliography]{revtex4-2}
\usepackage[T1]{fontenc}
\usepackage[utf8]{inputenc}
\usepackage{lmodern}
\usepackage{amsmath,amssymb,bm}
\usepackage{graphicx,booktabs,array,tabularx,longtable}
\usepackage{placeins}
\usepackage{xcolor}
\usepackage{hyperref}
\hypersetup{colorlinks=true,citecolor=blue!55!black,linkcolor=blue!55!black,urlcolor=blue!55!black}
\usepackage{microtype}
\newcommand{\disc}{\mathrm{disc}}
\newcommand{\tar}{\mathrm{tar}}
\newcommand{\Icgrid}{I_{c,\mathrm{grid}}}

\newcommand{\GThreeCPRRange}{1.38--2.40}
\newcommand{\GThreeMARRange}{1.35--1.88}
\newcommand{\GThreePeakThreeRange}{8.88--11.27}
\newcommand{\GThreeLocalThreeRange}{3.45--3.82}
\newcommand{\GThreePeakFiveRange}{13.82--15.71}
\newcommand{\GThreeLocalFiveRange}{8.36--9.34}
\newcommand{\GThreePeakSevenRange}{21.74--25.54}
\newcommand{\GThreeLocalSevenRange}{16.82--21.10}
\newcommand{\GThreeR}{9.432}
\newcommand{\GThreeLesser}{9.062}

\newcommand{\GThreeFDT}{0.325}

\newcommand{\GThreeAbsFDT}{1.141\times10^{-4}}

\newcommand{\MainRLCPRRange}{70.48--80.17}
\newcommand{\MainRLMARRange}{0.663--0.731}
\newcommand{\MainRLReconstructionRange}{0.040--0.049}
\newcommand{\WaveStepChange}{0.0157}
\newcommand{\WaveWaitChange}{0.0077}
\newcommand{\WaveCycleChange}{0.0022}

\newcommand{\SIref}[1]{\csname SIref@#1\endcsname}
\expandafter\def\csname SIref@sec:scomponents\endcsname{S4}
\expandafter\def\csname SIref@sec:sdetuning\endcsname{S9}
\expandafter\def\csname SIref@sec:sgthreepeaks\endcsname{S8}
\expandafter\def\csname SIref@sec:sresources\endcsname{S3}
\expandafter\def\csname SIref@sec:sstatistics\endcsname{S5}
\expandafter\def\csname SIref@sec:stime\endcsname{S6}
\expandafter\def\csname SIref@sec:stimewave\endcsname{S7}
\expandafter\def\csname SIref@tab:sbudgets\endcsname{S3}
\expandafter\def\csname SIref@tab:spenalty\endcsname{S6}
\expandafter\def\csname SIref@tab:sselected\endcsname{S4}
\expandafter\def\csname SIref@tab:sweights800\endcsname{S5}

\begin{document}
\title{Statistical consistency of finite baths for equilibrium and real-time Josephson transport}
\author{Ruixin Zhou}
\author{Yiyan Wang}
\author{Bing Dong}
\email{bdong@sjtu.edu.cn}
\affiliation{Key Laboratory of Artificial Structures and Quantum Control, Ministry of Education, Department of Physics and Astronomy, Shanghai Jiaotong University, Shanghai, China}
\begin{abstract}
Time-dependent simulations of superconducting junctions need electrode models that retain sharp spectral features and occupation statistics during propagation. We construct a finite dissipative bath by jointly fitting spectral response (retarded hybridization) and occupation information (lesser hybridization), with a soft penalty on subgap deviations from the fluctuation--dissipation relation. Coupled modes and matrix-valued gain and loss are optimized together. For a quadratic junction Hamiltonian, the resulting covariance dynamics does not require a periodic drive. We benchmark the construction using equilibrium Josephson currents and constant-bias multiple Andreev reflection (MAR) in a noninteracting quantum-dot junction. A fitted bath with 16 modes per electrode gives relative $L_2$ curve errors below 2.5\% for the equilibrium current--phase relation and below 2\% for the period-averaged MAR current over $0.5\leq eV/\Delta\leq2$. It also resolves third-, fifth- and seventh-order MAR conductance peaks without bath-size or damping extrapolation. Sampled peak positions agree with a matched continuum Floquet reference within one local voltage-grid spacing, while peak-height suppression increases with order. Direct propagation resolves the periodic current, and the bath retains accurate current curves at four shifted dot levels without refitting.
\end{abstract}
\maketitle

\section{Introduction}
\label{sec:intro}
Superconducting weak links support equilibrium supercurrents and nonlinear transport under voltage bias, as observed in nanowire junctions \citep{spanton2017cpr,nilsson2012mar}. Voltage switching and gate modulation motivate a description of the current from its initial transient through subsequent evolution. Direct time propagation can follow such processes without assuming a periodic drive. It must preserve superconducting coherence, the sharp gap-edge spectrum and occupation information over the relevant time interval. Subgap multiple Andreev reflection (MAR) under constant bias provides a demanding benchmark \citep{martinrodero2011review,averin1995ac,cuevas1996hamiltonian}. Its repeated electron--hole conversions and the longer Josephson period at lower voltage test both spectral resolution and long-time propagation.

Replacing continuous electrodes by finite baths makes direct propagation tractable, but introduces competing numerical requirements. A finite closed bath can produce recurrences that contaminate the long-time current. A finer discretization can extend the useful propagation time and improve spectral resolution, but enlarges the matrices evolved at every time step. Damping can suppress recurrences and smooth the discrete spectrum, but excessive broadening washes out narrow features and can distort frequency-dependent occupation statistics \citep{schwarz2016lddl,gruss2016relaxation,elenewski2021discretizations,wojtowicz2021anomalies}. A compact bath must therefore preserve spectral detail and occupation statistics for both equilibrium and long-time driven transport.

Continuum scattering and Green-function methods provide benchmarks for both average and oscillating currents in noninteracting voltage-biased superconducting junctions \citep{martinrodero2011review,averin1995ac,cuevas1996hamiltonian}. For normal leads, the auxiliary master equation approach (AMEA) fits retarded and Keldysh hybridizations using finite open reservoirs with matrix dissipation \citep{dorda2014amea,dorda2017optimized}. For superconducting electrodes, surrogate models fit a few effective levels to Matsubara hybridizations for equilibrium Josephson transport \citep{baran2023surrogate}. Chain Expansion uses Pad\'e approximants of the tunneling self-energy to construct finite chains for equilibrium currents and voltage-quench dynamics. Its long-time dynamics require longer chains \citep{bobok2025chain}. A compact equilibrium representation therefore also needs validation for driven dynamics.

In our previous study \citep{zhou2026realaxis}, we extended the driven Liouville--von Neumann (DLvN) approach to superconducting reservoirs. We fitted the retarded Nambu self-energy, including its normal and anomalous components, by optimizing mode energies, spectral weights and individual dampings. That construction described equilibrium Josephson currents, MAR and transient dynamics. Finite damping nevertheless broadened and suppressed the MAR conductance peaks; a Lorentzian convolution model was used to infer their amplitudes as damping approached zero. The present goal is a compact real-time electrode representation that controls both spectral and occupation errors, with equilibrium currents and MAR providing quantitative tests.

The same electrode model must also supply occupation information consistent with its thermal spectrum. In each electrode's own equilibrium frame, the exact spectral and occupation targets obey the fluctuation--dissipation theorem (FDT). A finite joint fit need not preserve this relation pointwise \citep{dorda2017optimized,schwarz2016lddl}. Where the superconducting electrode has weak subgap spectral weight, minimizing global target residuals need not control the relative statistical mismatch. In the comparisons below, a bath can give an accurate MAR average current while retaining a large equilibrium current--phase relation (CPR) error. Thus neither the target-fit error nor the driven average alone establishes the accuracy of a bath intended for both regimes.

We address these requirements with coupled bath modes and matrix-valued Lindblad gain and loss in Nambu space, following the auxiliary-bath fitting strategy of AMEA. The fit optimizes normal and anomalous intermode couplings, dot couplings and positive-semidefinite dissipative matrices. Its targets are the retarded hybridization, which describes spectral response, and the lesser hybridization, which contains occupation information. A soft penalty on normalized subgap FDT deviations makes the thermal relation an explicit part of the fit. The bath is determined solely from single-electrode targets, without device-current data, and then used for direct propagation with a prescribed junction Hamiltonian. We test the role of statistics by reconstructing equilibrium occupations at fixed retarded response and comparing fits with and without the FDT penalty.

We benchmark the construction on a noninteracting spin-degenerate dot between two finite-bandwidth Bardeen--Cooper--Schrieffer (BCS) electrodes. Equilibrium Josephson currents and constant-bias MAR provide complementary benchmarks against independent Green-function and Floquet references, isolating reservoir error from impurity-solver error. Three fits with 16 modes per electrode give few-percent accuracy for equilibrium and period-averaged current curves over the tested ranges. The same baths directly resolve third-, fifth- and seventh-order MAR conductance peaks. Their sampled positions agree with the reference within one local voltage-grid spacing, while residual peak-height suppression increases with order. Direct propagation resolves the periodic current, and four dot-level shifts test electrode reuse without refitting. Bath-size examples and weight comparisons delimit the tested fitting tradeoffs. The Supplemental Material \citep{supplemental} specifies the bath parameters and initial vectors, fitting and propagation protocols, component-resolved residuals, and numerical checks.

\section{Junction model and finite electrodes}
\label{sec:theory}

\subsection{Physical junction and transport regimes}
\label{sec:physical}
\begin{figure*}[!t]
 \centering\includegraphics[width=0.74\textwidth,height=0.66\textheight,keepaspectratio]{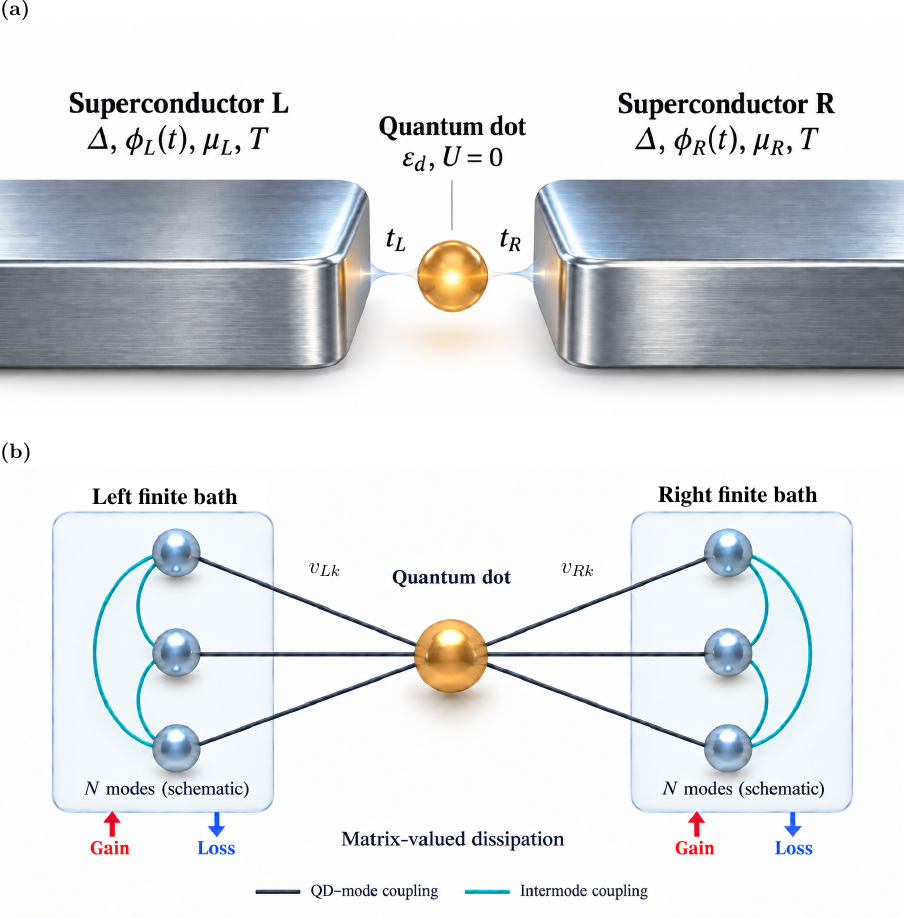}
 \caption{Physical S--QD--S junction and its finite open-bath representation. (a) A spin-degenerate dot level $\epsilon_d$ with $U=0$ couples to two rigid BCS electrodes. $\phi=\phi_L-\phi_R$ and $eV=\mu_R-\mu_L$ define the static CPR at $V=0$ and driven MAR at $\dot\phi=2eV/\hbar$. (b) Each electrode has $N$ bath modes; three are drawn per side. Dark links represent direct QD--mode couplings $v_{\alpha k}$, and teal links represent intermode terms. Every mode can couple directly to the dot in this generalized star. Red gain and blue loss arrows denote the positive-semidefinite matrices $\Gamma_2,\Gamma_1$, including correlated dissipation between modes. The zero-phase bath is fitted once and reused across phase differences, bias voltages and dot-level shifts. Phase and bias enter the tunneling, while a dot-level shift changes only the dot Hamiltonian. Reuse holds the electrode-frame gap, temperature, bandwidth and distribution fixed. Both panels are conceptual illustrations generated with OpenAI GPT Image, with physical labels added separately; they are not to scale.}
 \label{fig:model}
\end{figure*}

Figure~\ref{fig:model}(a) defines the physical superconductor--quantum-dot--superconductor (S--QD--S) junction. With $d_\sigma$ the dot operator and $c_{\alpha k\sigma}$ an electrode operator, the Hamiltonian is
\begin{align}
 H_{\mathrm{phys}}(t)&=H_d+\sum_{\alpha=L,R}H_\alpha^{\mathrm{BCS}}+H_T(t),\label{eq:physicalH}\\
 H_d&=\epsilon_d\sum_\sigma d_\sigma^\dagger d_\sigma,\label{eq:dotH}\\
 H_\alpha^{\mathrm{BCS}}&=\sum_{k\sigma}\xi_{\alpha k}c_{\alpha k\sigma}^\dagger c_{\alpha k\sigma}\notag\\
 &\quad+\sum_k\left(\Delta_\alpha c_{\alpha k\uparrow}^\dagger c_{\alpha,-k\downarrow}^\dagger+\mathrm{H.c.}\right),\label{eq:leadH}\\
 H_T(t)&=\sum_{\alpha k\sigma}\left[t_{\alpha k}e^{i\phi_\alpha(t)/2}
 d_\sigma^\dagger c_{\alpha k\sigma}+\mathrm{H.c.}\right].\label{eq:tunnelH}
\end{align}
Here $U=0$: there is no dot interaction term in the investigated Hamiltonian. The $s$-wave BCS gaps are rigid, $\Delta_L=\Delta_R=\Delta>0$, and the dot has no spin splitting or direct dissipation. The underlying normal-state dispersion $\xi_{\alpha k}=\epsilon_{\alpha k}-\mu_\alpha\in[-D,D]$ is measured from each electrode's chemical potential. Superconductivity enters through the pairing term in Eq.~\eqref{eq:leadH}, giving positive quasiparticle energies $\sqrt{\xi_{\alpha k}^2+|\Delta_\alpha|^2}$. A flat underlying normal-state density of states per spin $\rho_\alpha$ defines the BCS electrode. For energy-independent tunneling amplitude $t_\alpha$, we define the coupling scale $\Gamma_\alpha=\pi\rho_\alpha|t_\alpha|^2$, consistent with the hybridization normalization below.

Equations~\eqref{eq:leadH} and \eqref{eq:tunnelH} use the gauge in which electrode pairing is real and all phase dependence is in tunneling. The junction phase difference is $\phi=\phi_L-\phi_R$. At zero bias, we use $\phi_L=\phi/2$ and $\phi_R=-\phi/2$ to calculate the CPR $I(\phi)$. Each continuum electrode is assumed to remain thermal in its own frame, with single-particle energies measured from its chemical potential. In this gauge, a constant bias $eV=\mu_R-\mu_L$ is represented by $\phi_{L,R}(t)=\phi_{L,R}(0)\pm eVt/\hbar$. The junction phase difference therefore evolves as $\dot\phi=2eV/\hbar$.

The two calculations share one physical model: fixed phase and zero voltage for Josephson transport, and time-dependent phase at finite voltage for the period-averaged MAR current. We report the CPR positive left to right and the positive-bias MAR current positive right to left; Sec.~\ref{sec:currents} gives the current definitions. The finite electrode broadening $\eta$ is specified in the Green functions and target kernels, separately from the Hermitian Hamiltonian above, and compared with references at the same $\eta$.

\subsection{Continuum electrode and target hybridization}
We use $\hbar=e=k_B=\Delta=1$, except where units are restored. For the dot spinor $\psi_d=(d_\uparrow,d_\downarrow^\dagger)^T$, $h_d=\epsilon_d\tau_z$. To write the static target kernel, we place the electrode phase in the pairing by a basis transformation. An electrode mode of normal-state energy $\xi\in[-D,D]$ then has
\begin{equation}
 \begin{gathered}
 h_\alpha(\xi)=
 \begin{pmatrix}\xi&\Delta e^{i\phi_\alpha}\\
 \Delta e^{-i\phi_\alpha}&-\xi\end{pmatrix},
 \\
 \Lambda_\alpha^R(\omega)=\frac{\Gamma_\alpha}{\pi}
 \int_{-D}^{D}d\xi\,
 \tau_z[(\omega+i\eta)I-h_\alpha(\xi)]^{-1}\tau_z .
 \end{gathered}
 \label{eq:target}
\end{equation}
The two $\tau_z$ factors implement the opposite signs of particle and hole tunneling amplitudes. The scale $\Gamma_\alpha$ is the normal-state wide-band value of $-\operatorname{Im}\Lambda_{\alpha,11}^R$. The physical half-bandwidth is $D$; $\eta>0$ regularizes the electrode kernel, with no direct dot damping. With $z=\omega+i\eta$ and $\rho=\sqrt{\Delta^2-z^2}$ on the retarded branch, the integral is
\begin{equation}
 \Lambda_\alpha^R=-\frac{2\Gamma_\alpha}{\pi\rho}\arctan\!\frac{D}{\rho}
 \begin{pmatrix}z&-\Delta e^{i\phi_\alpha}\\-\Delta e^{-i\phi_\alpha}&z\end{pmatrix}.
 \label{eq:analytic}
\end{equation}
Unless stated otherwise, the benchmark uses $U=\epsilon_d=0$, $\Gamma_L=\Gamma_R=0.5\Delta$, $k_BT=0.02\Delta$, $D=20\Delta$ and $\eta=10^{-3}\Delta$. The continuum references use the same finite-$D$, finite-$\eta$ electrode target. The fitting half-window $W$, defined in Sec.~\ref{sec:methods}, is a separate numerical parameter.

We denote the electrode's lesser hybridization by $\Lambda_\alpha^<$ and define the hybridization spectral matrix $A_\alpha=i(\Lambda_\alpha^R-\Lambda_\alpha^A)$. They are the electrode embedding self-energies. In each electrode's equilibrium frame,
\begin{equation}
 \Lambda_\alpha^<(\omega)=i f_T(\omega)A_\alpha(\omega),
 \qquad f_T(\omega)=(e^{\omega/T}+1)^{-1}.
 \label{eq:targetfdt}
\end{equation}
In these conventions $(\Lambda^<)^\dagger=-\Lambda^<$, so we display its components in the Hermitian form $-i\Lambda^<$. It is the Fermi-weighted spectral matrix, with energy units. Retarded and lesser targets are related by the fluctuation--dissipation theorem (FDT), but a finite approximation need not preserve that relation pointwise.

\subsection{Finite-bath construction in Nambu space}
Each superconducting electrode is represented by a finite set of coupled bath modes with Lindblad gain and loss. We call this open representation a finite bath. The generalized-star geometry in Fig.~\ref{fig:model}(b) allows a direct dot coupling to each bath mode, together with couplings between modes of the same bath. For electrode $\alpha$, the real hopping vector is $v=(v_{\alpha1},\ldots,v_{\alpha N})^T$; we suppress the electrode index in the matrices below. Each bath includes normal and anomalous intermode couplings and full Nambu-space gain and loss matrices.

The calculation proceeds in two steps. We first fit the electrode hybridizations by adjusting the finite-bath Hamiltonian, dot couplings and dissipative matrices. We then keep these matrices fixed and obtain the current from the stationary or time-dependent junction covariance, as described in Sec.~\ref{sec:currents}.

Each electrode has $N$ bath modes, or $2N$ Nambu components. At zero phase, real symmetric matrices $E,D_m$, a real vector $v$, and a real lower-triangular matrix $L_2$ define
\begin{equation}
 \begin{gathered}
 h_b=\begin{pmatrix}E&D_m\\D_m&-E\end{pmatrix},
 \quad \Gamma_2=L_2L_2^T,\\
 \Gamma_1=Y\Gamma_2Y^T,
 \quad Y=\begin{pmatrix}0&I\\-I&0\end{pmatrix}.
 \end{gathered}
 \label{eq:param}
\end{equation}
The normal block $E$ describes mode energies and particle-number-conserving hopping; the anomalous block $D_m$ describes pairing between opposite-spin modes. We optimize these bath parameters, the dot--bath couplings and the gain/loss matrices at fixed physical electrode conditions. The gain and loss matrices $\Gamma_2,\Gamma_1$ are positive semidefinite. In Eq.~\eqref{eq:param}, $Y$ maps the particle and hole blocks $(p,h)^T$ to $(h,-p)^T$. It relates gain and loss within the chosen real particle--hole parameterization. The optimized anomalous block $D_m$ need not equal $\Delta I$. With $\Gamma_b=\Gamma_1+\Gamma_2$ and the $2N\times2$ coupling matrix $V_b=\begin{pmatrix}v&0\\0&-v\end{pmatrix}$,
\begin{align}
 g_b^R&=[\omega I-h_b+i\Gamma_b/2]^{-1},
 &\Lambda_\disc^R&=V_b^\dagger g_b^R V_b, \label{eq:discr}\\
 \Lambda_\disc^<&=iV_b^\dagger g_b^R\Gamma_2g_b^AV_b,
 &\Lambda_\disc^>&=-iV_b^\dagger g_b^R\Gamma_1g_b^AV_b. \label{eq:discless}
\end{align}
The subscript $\disc$ denotes a discretized-bath result, and $\Lambda_\disc^>$ is the greater hybridization. These are the quadratic Lindblad resolvents underlying open finite-bath representations \citep{dorda2017optimized,schwarz2016lddl}; our rate convention places half the total dissipation in the retarded denominator. The identity $i(g_b^R-g_b^A)=g_b^R\Gamma_b g_b^A$ gives
\[
\begin{aligned}
 A_\disc&=i(\Lambda_\disc^R-\Lambda_\disc^A)
          =V_b^\dagger g_b^R\Gamma_b g_b^AV_b\\
         &=i(\Lambda_\disc^>-\Lambda_\disc^<).
\end{aligned}
\]
This spectral identity follows from the total damping. The lesser kernel instead contains the gain matrix $\Gamma_2$, so the identity alone does not enforce its thermal weighting $-i\Lambda_\disc^<=f_TA_\disc$.

There are $3N(N+1)$ real parameters per electrode: the two symmetric blocks, the hopping vector and the triangular factor. The modewise model of Ref.~\citep{zhou2026realaxis} has $3N$ parameters $(\epsilon_k,v_k,\gamma_k)$, with fixed mode pairing and thermal mode occupations in its MAR bath. It includes anomalous Nambu hybridization, while restricting couplings between distinct bath modes. The present construction varies the Hamiltonian and dissipation together; Sec.~\ref{sec:size} discusses the resulting coefficient count and numerical cost.

\subsection{Phase covariance and fixed-bath reuse}
For electrode $\alpha$, define the $2\times2$ Nambu rotation $W_\alpha=e^{i\tau_z\phi_\alpha/2}$. Its bath-space extension is $U_\alpha=\operatorname{diag}(e^{i\phi_\alpha/2}I_N,e^{-i\phi_\alpha/2}I_N)$. Rotating $h_b$ and both $\Gamma_j$ as $X\mapsto U_\alpha XU_\alpha^\dagger$ gives the static kernel
\begin{equation}
 \Lambda_\alpha^{R,<}(\omega;\phi_\alpha)=W_\alpha\Lambda_{\alpha,0}^{R,<}(\omega)W_\alpha^\dagger .
 \label{eq:phase}
\end{equation}
Equivalently, keep the zero-phase bath matrices fixed and set $V_b(\phi_\alpha)=V_bW_\alpha^\dagger$. The bath-to-dot block is then $H_{db,\alpha}=W_\alpha V_b^\dagger$. For a prescribed time-dependent phase, this hopping construction gives the two-time kernel
\begin{equation}
 \Lambda_\alpha^{R,<}(t,t')=W_\alpha(t)\Lambda_{\alpha,0}^{R,<}(t-t')W_\alpha^\dagger(t') .
 \label{eq:twotime}
\end{equation}
The voltage-phase construction is standard in superconducting transport \citep{cuevas1996hamiltonian,bobok2025chain}.

For the constant positive bias used in the benchmarks, the hopping phases are generated by $\phi_L(t)=Vt$ and $\phi_R(t)=-Vt$, so $\dot\phi=2V$. The particle hopping matrix element from bath to dot is $H_{d,\alpha k}=v_{\alpha k} e^{i\phi_\alpha(t)/2}$; the hole hopping has the conjugate phase and the Nambu minus sign. With Fourier convention $\int d\tau\,e^{i\omega\tau}\Lambda(\tau)$, the normal particle kernel is shifted as $\Lambda_{\alpha,11,0}(\omega+\dot\phi_\alpha/2)$. The target occupation is correspondingly $f_T(\omega+\dot\phi_\alpha/2)=f_T(\omega-\mu_\alpha)$. Thus $\mu_L=-V/2$, $\mu_R=+V/2$ and $V=\mu_R-\mu_L$.

For a phase drive, zero-phase bath blocks and dissipators remain fixed; the hopping carries the drive. Gate modulation enters through the dot Hamiltonian. Neither requires a periodic drive. Reuse requires unchanged pairing magnitude, bandwidth, temperature and distribution in the electrode frame. Related transferability of reservoir broadening is discussed in driven Liouville--von Neumann approaches \citep{zelovich2017parameterfree}.

Kernel accuracy propagates through the device response. At fixed physical parameters, let $G_d^R=[\omega I-\epsilon_d\tau_z-\Lambda_L^R-\Lambda_R^R]^{-1}$ and $\delta\Lambda_\alpha^R=\Lambda_{\alpha,\disc}^R-\Lambda_{\alpha,\tar}^R$. The resolvent identity gives
\begin{equation}
 G_{d,\disc}^R-G_{d,\tar}^R
 =G_{d,\disc}^R(\delta\Lambda_L^R+\delta\Lambda_R^R)G_{d,\tar}^R .
 \label{eq:resolvent}
\end{equation}
The device resolvents weight the hybridization residual across frequency, particularly near resonances. Changing $\epsilon_d$ therefore changes the device response while leaving the fitted electrode unchanged, providing a direct test of bath reuse. The corresponding derivative is $\partial G_d^R/\partial\epsilon_d=G_d^R\tau_zG_d^R$. It shows why a changed dot level can alter the sensitivity to an unchanged electrode residual.

\subsection{Steady-state CPR, reconstructed CPR and driven current}
\label{sec:currents}
The quadratic Lindblad equation propagates the covariance for a prescribed junction Hamiltonian. Its stationary solution gives the Josephson CPR, and constant-bias propagation provides the MAR benchmark. An equilibrium reconstruction of the covariance provides a separate test of the stationary statistics.

For a quadratic Hamiltonian and linear fermionic Lindblad operators, covariance dynamics closes \citep{schwarz2016lddl,barthel2022quadratic}. The full spinor $\Psi$ starts with $(d_\uparrow,d_\downarrow^\dagger)^T$, followed by the $2N$ Nambu components of each bath. Let $H(t)$ be its single-particle Hamiltonian, and $\Gamma_{\mathrm{tot}}=\Gamma_{1,\mathrm{full}}+\Gamma_{2,\mathrm{full}}$ its total damping. The covariance $C_{ij}=\langle\Psi_j^\dagger\Psi_i\rangle$ is an $M\times M$ matrix, with $M=2+4N$. With no direct dot dissipation,
\begin{equation}
 \dot C=-i[H(t),C]-\tfrac12\{\Gamma_{\mathrm{tot}},C\}+\Gamma_{2,\mathrm{full}} .
 \label{eq:evolution}
\end{equation}
At zero voltage and fixed phase, a stable finite open system has stationary covariance $C_{\mathrm{ss}}$:
\begin{equation}
 \mathcal M C_{\mathrm{ss}}+C_{\mathrm{ss}}\mathcal M^\dagger=\Gamma_{2,\mathrm{full}},
 \qquad \mathcal M=iH+\Gamma_{\mathrm{tot}}/2 .
 \label{eq:lyapunov}
\end{equation}
Its current is the \emph{finite-bath steady-state CPR}, $I_{\mathrm{ss}}(\phi)$, shortened to steady-state CPR below. The finite-system state is often called a nonequilibrium steady state, because its Markovian statistics can depart from thermal equilibrium even at zero bias. For a stable static system, solving Eq.~\eqref{eq:lyapunov} and long-time propagation give the same $C_{\mathrm{ss}}$. Connections to driven Liouville--von Neumann evolution are discussed in \citep{hod2016lindblad}.

To diagnose statistics while retaining the complete retarded response, we calculate
\begin{equation}
 \begin{gathered}
 \mathcal G^R=[\omega I-H+i\Gamma_{\mathrm{tot}}/2]^{-1},\\
 C_{\mathrm{rec}}=\int_{-\infty}^{\infty}\frac{d\omega}{2\pi}\,
 f_T(\omega)i(\mathcal G^R-\mathcal G^A).
 \end{gathered}
 \label{eq:samer}
\end{equation}
We call this operation \emph{fixed-response equilibrium reconstruction}. Its \emph{reconstructed CPR}, $I_{\mathrm{rec}}(\phi)$, uses $C_{\mathrm{rec}}$ at unchanged $H,\Gamma_{\mathrm{tot}}$ and hence unchanged retarded response. It diagnoses equilibrium statistics rather than solving the fitted gain/loss problem. The covariance $f_T(H)$ describes the isolated Hermitian Hamiltonian and omits the effect of damping on its equilibrium spectral weight. Equation~\eqref{eq:samer} instead thermally weights the full broadened spectral function. For a stable system with no undamped modes, $i(\mathcal G^R-\mathcal G^A)=\mathcal G^R\Gamma_{\mathrm{tot}}\mathcal G^A$, giving
\begin{equation}
 C_{\mathrm{ss}}-C_{\mathrm{rec}}=\int_{-\infty}^{\infty}\frac{d\omega}{2\pi}\,
 \mathcal G^R[\Gamma_{2,\mathrm{full}}-f_T(\omega)\Gamma_{\mathrm{tot}}]\mathcal G^A.
 \label{eq:statisticaldifference}
\end{equation}
Equation~\eqref{eq:statisticaldifference} expresses the covariance change caused by replacing the constant gain matrix by the frequency-dependent equilibrium weighting $f_T(\omega)\Gamma_{\mathrm{tot}}$. The reconstruction is used for this comparison only; the transport calculations retain the fitted gain and loss matrices.

The dot entries obey $C_{11}=\langle d_\uparrow^\dagger d_\uparrow\rangle$ and $C_{22}=1-\langle d_\downarrow^\dagger d_\downarrow\rangle$, so the total dot occupation is $n_d=1+C_{11}-C_{22}$. Choose left current into the dot and right current out of it:
\begin{equation}
 \begin{split}
 I_L&=2\operatorname{Im}\sum_{j\in L}(H_{1j}C_{j1}-H_{2j}C_{j2}),\\
 I_R&=-2\operatorname{Im}\sum_{j\in R}(H_{1j}C_{j1}-H_{2j}C_{j2}).
 \end{split}
 \label{eq:current}
\end{equation}
Here $I_L,I_R$ are particle-number currents, so $\dot n_d=I_L-I_R$. The zero-bias current operator is $\mathcal I[C]=(I_L[C]+I_R[C])/2$, positive left to right. Thus $I_{\mathrm{ss}}=\mathcal I[C_{\mathrm{ss}}]$ and $I_{\mathrm{rec}}=\mathcal I[C_{\mathrm{rec}}]$ use the same operator and phase convention. The \emph{equilibrium reference CPR}, $I_{\mathrm{ref}}(\phi)$, is calculated independently for the continuous electrodes. Reported CPR errors refer to $I_{\mathrm{ss}}$ unless explicitly labeled reconstructed or reference.

At positive $V=\mu_R-\mu_L$, MAR flows right to left and we report $I_{\mathrm{MAR}}=-\overline{(I_L+I_R)/2}$, where the bar denotes a period average. Restoring units multiplies these particle currents by the positive elementary charge. The Floquet lead-label convention is specified in the Supplemental Material.

\section{Fitting and transport calculations}
\label{sec:methods}

\subsection{Fitting spectral and statistical response}
The fit uses single-electrode kernels, without device-current data in the loss. At zero phase, $\Lambda^R$ is complex symmetric and $-i\Lambda^<$ is Hermitian. Their independent entries are $11,12,22$: six real retarded functions and four lesser functions. The dependent entries obey $\Lambda^R_{21}=\Lambda^R_{12}$ and $\Lambda^<_{21}=-(\Lambda^<_{12})^*$. Figure~\ref{fig:fullkernel} shows all independent components on a common full window; signed residuals and subgap enlargements appear in supplemental Sec.~\SIref{sec:scomponents}.

With $\|X\|_{\mathrm{ind}}^2=|X_{11}|^2+|X_{22}|^2+|X_{12}|^2$, frequency quadrature weights $q_j$ and importance weights $s_j$, define
\begin{equation}
 \begin{aligned}
 L_R&=\sum_jq_js_j\|\Lambda^R_\disc-\Lambda^R_\tar\|_{\mathrm{ind}}^2,\\
 L_<&=\sum_jq_js_j\|\Lambda^<_\disc-\Lambda^<_\tar\|_{\mathrm{ind}}^2.
 \end{aligned}
 \label{eq:rl}
\end{equation}
Multiplication by $-i$ leaves the lesser residual norm unchanged. The Hermitian FDT defect is $K=-i\Lambda^<_\disc-f_TA_\disc$. On $B=\{0.03\leq|\omega|/\Delta\leq0.8\}$, its normalized components are
\begin{equation}
 \begin{aligned}
 r_{ii}&=\frac{K_{ii}}{A_{\disc,ii}+\varepsilon_r},\\
 r_{12}&=\frac{K_{12}}{\sqrt{\max[(A_{\disc,11}+\varepsilon_r)(A_{\disc,22}+\varepsilon_r),\varepsilon_r^2]}}.
 \end{aligned}
 \label{eq:ratios}
\end{equation}
Here $\varepsilon_r=10^{-6}$ in units with $\Delta=1$; the anomalous denominator avoids division by a spectral entry that can cross zero. The least-squares objective is
\begin{equation}
 \begin{split}
 L={}&L_R+w_<^2L_<+\lambda_d^2\sum_{\omega_j\in B}q_j(r_{11}^2+r_{22}^2)\\
 &+\lambda_a^2\sum_{\omega_j\in B}q_j[(\operatorname{Re}r_{12})^2+(\operatorname{Im}r_{12})^2].
 \end{split}\label{eq:loss}
\end{equation}
At each frequency, the FDT penalty contains four real residuals: the two diagonal entries and the real and imaginary parts of the off-diagonal entry. Hermiticity gives real $K_{11},K_{22}$ and $K_{21}=K_{12}^*$, so the $(2,1)$ entry adds no independent residual.

With $w_<=1$, we compare retarded--lesser fits without the FDT penalty (RL) against fits including it (RLF). Their coefficients are $(\lambda_d,\lambda_a)=(0,0)$ and $(20,20)$, respectively. Positivity and Nambu structure are imposed by Eq.~\eqref{eq:param}, while FDT remains a soft penalty. Writing $\delta\Lambda^<=\Lambda^<_\disc-\Lambda^<_\tar$ and $\delta A=A_\disc-A_\tar$ gives
\begin{equation}
 -i\delta\Lambda^<=f_T\delta A+K.\label{eq:split}
\end{equation}
For an exact fit, retarded and lesser targets already satisfy FDT. At finite bath size, the penalty changes the relative cost of spectral and statistical residuals. We use $B$ as a fixed interior-subgap working band; its bounds are numerical choices held unchanged across the comparisons and are not optimized here. Training nodes outside $B$, including the central interval, remain in the retarded/lesser objective. The reported FDT band RMS applies only to $B$.

\subsection{Frequency weights and optimization protocols}
The bath size $N$, training-frequency count $N_\omega$ and validation grid are distinct. All reported fits use $N_\omega=600$ uniformly spaced training nodes on $[-1.7W,1.7W]$, with $W=3\Delta$, and equal quadrature weights $q_j=1$. The importance weight $s_j$ is 1 inside $[-W,W]$, 0.1 outside, and is multiplied by $g$ for $|\omega|<0.98\Delta$. It weights only $L_R$ and $L_<$; the FDT terms retain their separate weights in Eq.~\eqref{eq:loss}. Changing $g$ therefore changes retarded/lesser importance on a fixed frequency grid. Such choices also matter in established AMEA and superconducting effective-model constructions \citep{dorda2017optimized,baran2023surrogate}.

MATLAB \texttt{lsqnonlin} minimizes Eq.~\eqref{eq:loss} with a trust-region-reflective algorithm and an analytic Jacobian, including derivatives of the spectral denominators in Eq.~\eqref{eq:ratios}. The optimized coefficients determine a physical bath through Eq.~\eqref{eq:param}; they are distinct from the external choices of $N$, frequency weights and FDT coefficients. No device current enters the least-squares residual.

Each fit uses four stages followed by a continuous all-parameter extension of 800 iterations. Paired RL/RLF comparisons start from identical parameter vectors and use identical stage limits; we refer to these as shared-start pairs. Supplemental Table~\SIref{tab:sbudgets} specifies the active parameter subsets and evaluation budgets. These finite budgets do not establish a global minimum or tolerance convergence.

Table~\ref{tab:groups} identifies the baths used below. The three principal RLF baths have $N=16$ and $g=3$; their matrices remain unchanged across the joint-current, local-peak and waveform tests. The size examples use the individual initial vectors specified in supplemental Sec.~\SIref{sec:sresources}. They were selected from multiple initializations to illustrate decreasing loss and CPR error within each objective, and do not represent an average convergence curve. The controlled $N=16$ pairs and the displayed $N=32$ pair are shared-start comparisons.

\begin{table*}[t]
\centering
\caption{Baths used in the principal comparisons. All use $g=3$, $N_\omega=600$, $w_<=1$ and four stages followed by 800 all-parameter iterations. RL has zero FDT coefficients; RLF has coefficients 20. The index $s$ identifies the initial parameter vector.}
\label{tab:groups}
\begin{tabularx}{\textwidth}{lXX}
\toprule Comparison & Bath parameters & Purpose\\\midrule
Joint transport & $N=16$, RLF, $s=0,1,2$ & CPR, time evolution, MAR and local peaks\\
Paired diagnostic & $N=16$, RL/RLF, $s=0,1,2$; $N=32$, RL/RLF, $s=4$ & Original and fixed-response reconstructed CPR\\
Size examples & $N=8,12,16,24,32$, RL/RLF; archived initial vectors & Attainable loss and current errors at each size\\
Electrode reuse & Principal $N=16$ RLF bath, $s=0$ & Four changed dot levels with fixed electrodes\\
\bottomrule
\end{tabularx}
\end{table*}

Independent offset-grid errors include all four Nambu entries:
\begin{equation}
 \begin{gathered}
 \epsilon_X(\Omega)=\left[\frac{\sum_{\omega_j\in\Omega}\|X_\disc-X_\tar\|_F^2}
 {\sum_{\omega_j\in\Omega}\|X_\tar\|_F^2}\right]^{1/2},\\
 X=\Lambda^R,\Lambda^<,A.
 \end{gathered}
 \label{eq:kernelerror}
\end{equation}
We evaluate these norms on 24007 independent nodes in $[-3,3]\Delta$. Internal FDT consistency is measured separately by the root-mean-square (RMS) value of $\|K\|_F/\|A_\disc\|_F$ on $B$, using points with $\|A_\disc\|_F>10^{-8}$. Regional norms and absolute residuals are reported in supplemental Sec.~\SIref{sec:scomponents}.

\subsection{Transport calculations and error measures}
The finite-bath steady-state CPR uses Eq.~\eqref{eq:lyapunov} on 40 fixed phases, with a finite-bandwidth Matsubara Green-function reference. Reconstructed CPRs use Eq.~\eqref{eq:samer} on those phases. The MAR reference uses Floquet nonequilibrium Green functions (NEGF) for the same model \citep{jauho1994timedependent,averin1995ac,cuevas1996hamiltonian}. Both references match $D$ and the electrode-only $\eta$.

Standard MAR curves use 100 voltages in $0.5\leq eV/\Delta\leq2$. Fourth-order Runge--Kutta (RK4) propagation starts from $C(0)=f_T[H(0)]$ and uses $dt=0.04$. We allow an initial interval $t_s=225$ for transients to decay, then average over 12 Josephson periods. The phase evolution gives $T_J=2\pi/|\dot\phi|=\pi/|V|$. Waiting-time refinements test the adequacy of $t_s$. Endpoint-inclusive trapezoidal integration gives the average current. The four-level detuning results use the refined protocol $(t_s,dt)=(450,0.02)$, with the same averaging duration. The size examples use $t_s=225$, average over $12T_J$, and normally use $dt=0.04$. Their propagation steps pass separate stability and refinement checks; the selected $N=8$ RL bath requires $dt=0.0025$ because of its stronger damping. For any specified current curve,
\begin{equation}
 \begin{gathered}
 \epsilon_I=\frac{\|I-I_{\mathrm{ref}}\|_2}{\|I_{\mathrm{ref}}\|_2},\qquad
 \Icgrid=\max_j|I(\phi_j)|,\\
 \epsilon_{I_c,\mathrm{grid}}=\frac{|\Icgrid-\Icgrid^{\mathrm{ref}}|}{\Icgrid^{\mathrm{ref}}}.
 \end{gathered}
 \label{eq:currenterror}
\end{equation}
The CPR norm and sampled critical current use the same 40 phases for the finite bath and equilibrium reference. MAR currents and conductances are compared on identical voltage nodes. Transport figures and peak tables denote the differential conductance $dI/dV$ by $G$. Conductances use central secants with one-sided endpoints, as in MATLAB \texttt{gradient}; local peak-height errors are defined below.

Waiting-time extension and time-step reduction test the propagated currents, and energy-grid and sideband refinement test the Floquet reference \citep{de2023periodic}. Charge balance supplies a further integration check:
\begin{equation}
 \overline I_L-\overline I_R
 =\frac{n_d(t_1)-n_d(t_0)}{t_1-t_0}+r_{\mathrm{num}}.
 \label{eq:balance}
\end{equation}
The absolute residual is $\epsilon_{\mathrm{bal}}=|r_{\mathrm{num}}|$. The refinement settings, sampled voltages and charge-balance residuals are specified in supplemental Secs.~\SIref{sec:stime}, \SIref{sec:sgthreepeaks} and \SIref{sec:sdetuning}, including the coarse-step detuning results.

\subsection{Matched continuum references}
\label{sec:references}
The continuum reference must use the same bandwidth and electrode broadening as the fitting target. Otherwise its discrepancy from the finite bath includes a change of physical kernel. For equal couplings, define $\omega_n=(2n+1)\pi T$, $u_n=\omega_n+\eta$, $s_n=\sqrt{u_n^2+\Delta^2}$ and $\Gamma=\Gamma_L+\Gamma_R$. The finite-bandwidth factor is
\begin{equation}
 g_n=\frac{2\Gamma}{\pi s_n}\arctan(D/s_n).
 \label{eq:bandwidthfactor}
\end{equation}
The equilibrium current in the stated phase convention follows from
\begin{equation}
 \begin{aligned}
 I_{\mathrm{ref}}(\phi)&=-2T\Delta^2\sin\phi\sum_{n\geq0}\frac{g_n^2}{Q_n(\phi)},\\
 Q_n(\phi)&=(\omega_n+g_nu_n)^2+\epsilon_d^2\\
 &\quad+g_n^2\Delta^2\cos^2(\phi/2).
 \end{aligned}
 \label{eq:referencecpr}
\end{equation}
The bare-dot term contains $\omega_n$ because the dot has no direct broadening. Cutoff refinement and independent real-axis integration check the equilibrium reference. The calculation retains the target broadening $\eta=0.001\Delta$ throughout; supplemental Sec.~\SIref{sec:stime} gives the convergence checks and the comparison with $\eta=0$.

The driven continuum calculation uses Floquet NEGF with the analytic retarded kernel in Eq.~\eqref{eq:analytic} and its thermal lesser component in each electrode frame. At voltage $V$ in the stated units, the sideband cutoff and energy half-window are
\begin{equation}
 \begin{aligned}
 N_F&=\min[18,\lceil2\Delta/V\rceil+6],\\
 W_F&=\max[9\Delta,\Delta+N_FV+2\Delta].
 \end{aligned}
 \label{eq:mainfloquet}
\end{equation}
The Floquet integration evaluates gap and band edges directly at finite positive $\eta$. Its energy window $W_F$ is distinct from the physical half-bandwidth $D$ and fitting half-window $W$.

Energy-grid and sideband refinements check the driven reference independently of finite-bath propagation. On the standard voltage grid, energy refinement changes the current norm by less than $0.0004\%$ and its discrete derivative by less than $0.02\%$. The Floquet calculation benchmarks the MAR average; propagation refinement checks the finite-bath waveform. Supplemental Sec.~\SIref{sec:stime} gives the settings, precise changes and current-direction translation between implementations. The lower-voltage peak windows have separate reference checks.

\subsection{Local MAR peaks}
\label{sec:peakmethods}
The three principal $N=16$ RLF baths ($g=3$) are tested in local voltage windows around the third-, fifth- and seventh-order MAR peaks. Both solvers use identical voltage nodes and the same discrete derivative. Each peak is an interior sampled maximum, with absolute relative height error $|G_{\disc}^{\max}-G_{\mathrm F}^{\max}|/|G_{\mathrm F}^{\max}|$ relative to the Floquet maximum in that window. Peak positions are reported at the sampled resolution, without subgrid interpolation.

Nested voltage grids, refined Floquet energy grids and local waiting/step comparisons test numerical sensitivity near the peaks. The windows, waiting times and refinement settings for every order and initialization are specified in supplemental Sec.~\SIref{sec:sgthreepeaks}.

\section{Statistical consistency and the equilibrium current}
\label{sec:results}\label{sec:diagnostic}\label{sec:kernelresults}\label{sec:penalty}
\subsection{Spectral fitting and statistical accuracy}
\begin{figure*}[t]
\centering\includegraphics[width=0.86\textwidth,height=0.66\textheight,keepaspectratio]{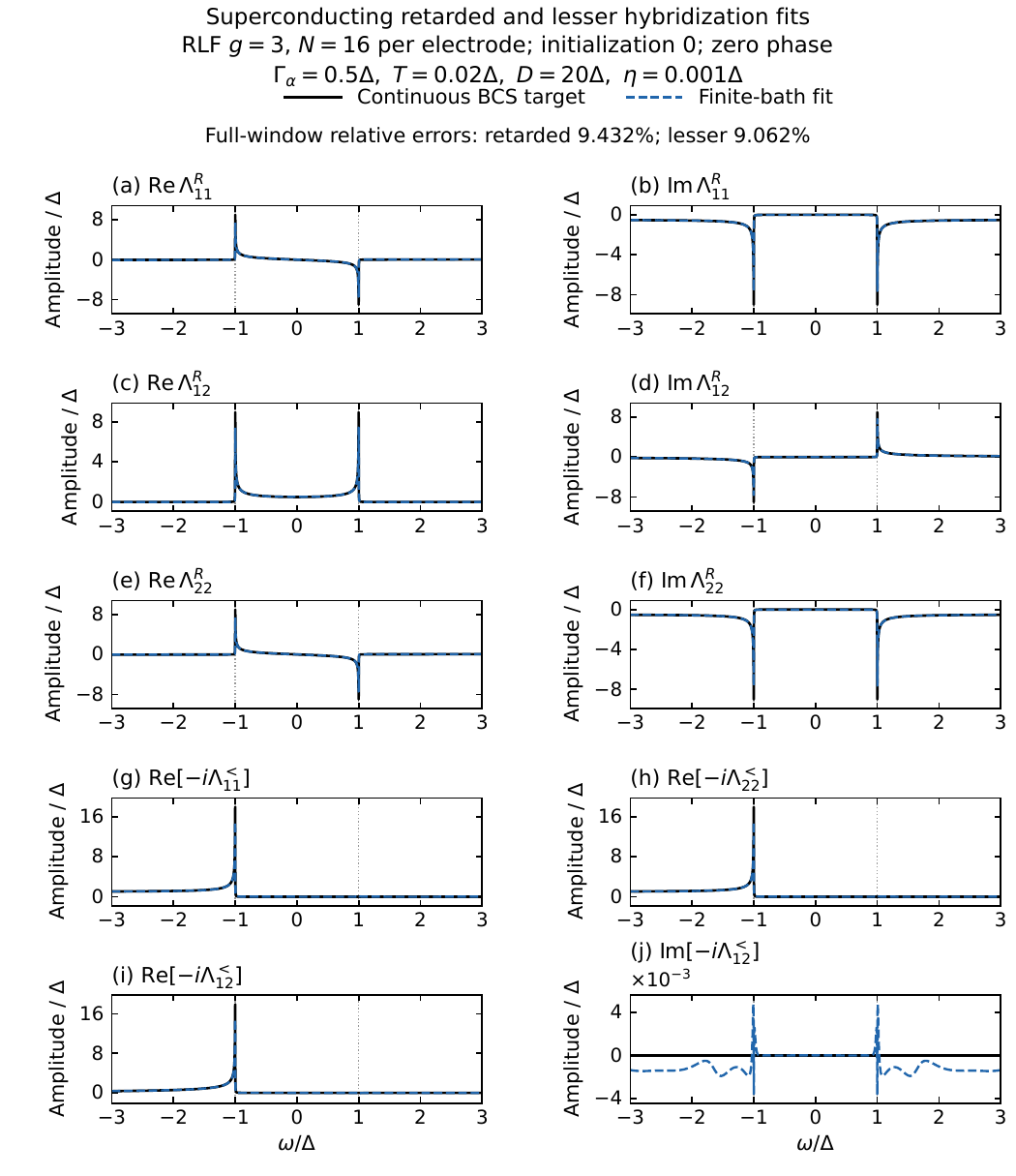}
\caption{Independent superconducting hybridization components for the principal $N=16$, $g=3$ RLF bath, initialization 0. Black is the BCS target; blue dashed is the finite bath. The electrode has $\Gamma_\alpha=0.5\Delta$, $T=0.02\Delta$, $D=20\Delta$, $\eta=0.001\Delta$ and zero phase. (a--f) Real and imaginary parts of $\Lambda^R_{11},\Lambda^R_{12},\Lambda^R_{22}$. (g--j) Real diagonal and real/imaginary anomalous components of the Hermitian matrix $-i\Lambda^<$. Symmetry determines the remaining entries. All panels use 24007 validation nodes in $[-3,3]\Delta$; dotted vertical lines mark $\pm\Delta$. Ordinates are scaled separately. The zero anomalous imaginary target is retained.}
\label{fig:fullkernel}
\end{figure*}

The joint fit reproduces the main gap-edge structure of both hybridizations with a common Hamiltonian and gain/loss matrices. Figure~\ref{fig:fullkernel} shows their independent components for the principal $N=16$ RLF bath with initialization 0. The retarded and lesser relative full-matrix errors on $[-3,3]\Delta$ are \GThreeR\% and \GThreeLesser\%, respectively. Component-resolved signed residuals and subgap enlargements are given in supplemental Sec.~\SIref{sec:scomponents}.

Inside the gap, target-fit accuracy and internal statistical consistency give different information. On the FDT band $B=\{0.03\leq|\omega|/\Delta\leq0.8\}$, this bath's lesser residual RMS is $2.336\times10^{-2}\Delta$, exceeding the target RMS of $2.220\times10^{-3}\Delta$. Its normalized internal FDT RMS on the same band is nevertheless \GThreeFDT\%, compared with 24.323\% for its shared-start RL counterpart (supplemental Table~\SIref{tab:spenalty}). Target agreement measures closeness to the continuum electrode, while internal FDT consistency uses the finite bath's own spectrum.

Equation~\eqref{eq:split} explains how these results coexist. On the same band $B$, the absolute RMS of $K$ is only $\GThreeAbsFDT\,\Delta$, so the lesser residual is dominated by $f_T\delta A$. The fitted spectral RMS exceeds the target's on this band, as quantified in supplemental Sec.~\SIref{sec:scomponents}. The full retarded norm includes real parts and does not measure this spectral mismatch alone. These kernel comparisons do not determine a current-error fraction: the device covariance further weights statistical deviations through the resolvents in Eq.~\eqref{eq:statisticaldifference}. We assess their effect on the current using a diagnostic that keeps the retarded response fixed.

The penalty allocates part of a finite bath's fitting capacity to the thermal relation obeyed by the exact targets. It can reduce normalized statistical mismatch while increasing a full-window target residual, as the paired comparisons below illustrate. Spectral, statistical and transport errors consequently require separate assessment.

\subsection{Changing statistics at fixed retarded response}
Accurate driven averages can coexist with a large equilibrium error. This occurs in the three shared-start RL/RLF pairs at $N=16$ and $g=3$, fitted with identical stage limits and 800 all-parameter iterations. Their original steady-state CPR errors are \MainRLCPRRange\% for RL and \GThreeCPRRange\% for RLF. Yet RL gives smaller MAR-current errors, \MainRLMARRange\%, compared with \GThreeMARRange\% for RLF.

\begin{figure*}[t]
\centering\includegraphics[width=\linewidth,height=0.66\textheight,keepaspectratio]{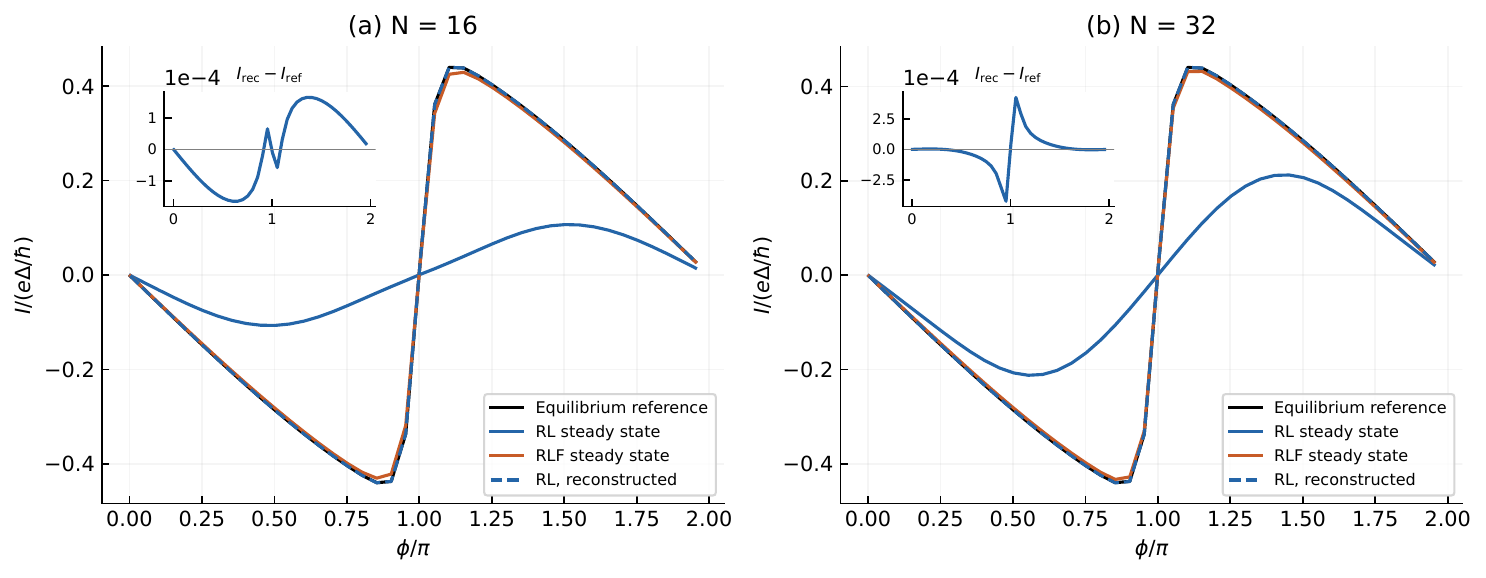}
\caption{Original and reconstructed equilibrium currents for shared-start RL/RLF pairs. (a) Principal $N=16$ comparison, initialization 0. (b) $N=32$ comparison, initialization 4. Both use $g=3$, four fitting stages plus 800 iterations and the physical parameters of Fig.~\ref{fig:fullkernel}, with $U=\epsilon_d=0$. Black: continuous-electrode reference. Solid blue/red: original RL/RLF stationary Lindblad currents. Dashed blue: RL current after equilibrium reconstruction at fixed Hamiltonian and total damping. The dashed curve diagnoses statistics; it is not used in driven propagation. At $N=32$, the RL CPR error falls from 59.33\% to 0.0459\% under reconstruction, while the original RLF error is 1.684\%. Insets magnify the reconstructed-minus-reference difference.}
\label{fig:samer}
\end{figure*}

Figure~\ref{fig:samer}(a) shows the discrepancy directly for initialization 0: the original RL current has a much smaller amplitude and a smoother phase dependence near $\phi=\pi$ than the reference. Equilibrium reconstruction at unchanged Hamiltonian and total damping brings the curve close to the reference. Across the three pairs, it reduces the RL CPR errors to \MainRLReconstructionRange\%. The fitted retarded response can thus support a much more accurate equilibrium current when thermal statistical weighting is imposed.

The $N=32$ pair in Fig.~\ref{fig:samer}(b) shows that smaller target residuals alone do not ensure a more accurate equilibrium current. RL has lower full-window retarded and lesser errors (3.965\% and 3.784\%) than RLF (6.974\% and 6.953\%). Its CPR error is nevertheless 59.33\%, compared with 1.684\% for RLF. The normalized FDT RMS on $B$ is also larger for RL: 16.20\%, versus 0.268\% for RLF. Reconstructing the RL statistics reduces its CPR error to 0.0459\% while retaining the complete retarded response.

For the $N=32$ RLF bath, reconstruction changes the CPR error from 1.684\% to 0.731\%. Much of the statistical discrepancy has therefore been reduced in the original RLF dynamics, while finite-response error remains in the reconstructed current. The reconstruction tests how the remaining statistical mismatch affects this device, complementing the electrode-kernel metrics.

Linearity of the current operator gives a useful signed identity,
\begin{equation}
 I_{\mathrm{ss}}-I_{\mathrm{ref}}
 =(I_{\mathrm{ss}}-I_{\mathrm{rec}})+(I_{\mathrm{rec}}-I_{\mathrm{ref}}).
 \label{eq:currentsplit}
\end{equation}
The two terms need not be orthogonal as phase-grid vectors. Their norm percentages cannot be added or subtracted as independent error components. The large reduction observed here identifies a statistical contribution without assigning a universal additive fraction to it.

The large RL discrepancy persists under numerical and optimization checks. All displayed stationary currents pass covariance, continuity and particle--hole checks, and two reconstruction integration settings differ by less than $2\times10^{-13}$ of the reference peak for the $N=32$ pair. A separate additional 800 optimization iterations for the six principal $N=16$ baths leave RL CPR errors at 74.42--80.98\%, compared with 0.707--1.726\% for RLF. Supplemental Sec.~\SIref{sec:sstatistics} gives the stationary residuals, integration procedure and individual cases.

\subsection{What the FDT penalty changes}
The controlled comparisons support adding the statistical constraint when the same bath must describe equilibrium and driven transport. It improves the balance between the target response and the occupation relation relevant to the stationary current. The resulting fitted gain and loss matrices enter the same covariance equation, Eq.~\eqref{eq:evolution}, for both regimes.

The tradeoff depends on the observable and fitting budget. In the principal $N=16$ pairs, RL already gives accurate MAR averages despite its large CPR error; adding the penalty reduces CPR error while modestly increasing MAR-current error. This does not establish that MAR is insensitive to statistics. At $N=32$, RLF improves both: the original RL and RLF MAR errors are 1.052\% and 0.472\%, respectively. Refitting changes both the retarded response and the gain matrix, so this comparison does not isolate a statistical contribution to driven transport. A driven analogue of the equilibrium reconstruction has not been tested here. The practical criterion is accuracy in both regimes.

\section{Bath size, initialization and fitting effort}
\label{sec:size}\label{sec:budget}\label{sec:grid}\label{sec:design}
We next examine bath size, frequency weights and fitting effort to motivate the $N=16$ working point used in Sec.~\ref{sec:joint}. Increasing $N$ supplies more poles and matrix coefficients, but a lower transport error is not guaranteed at every finite-budget endpoint. The loss concerns electrode functions, whereas the CPR weights their residuals through the device response. Initial conditions and local minima further affect the attainable fit, making the initial vectors and objective essential to interpreting a size comparison.

\begin{figure*}[t]
\centering\includegraphics[width=\linewidth,height=0.66\textheight,keepaspectratio]{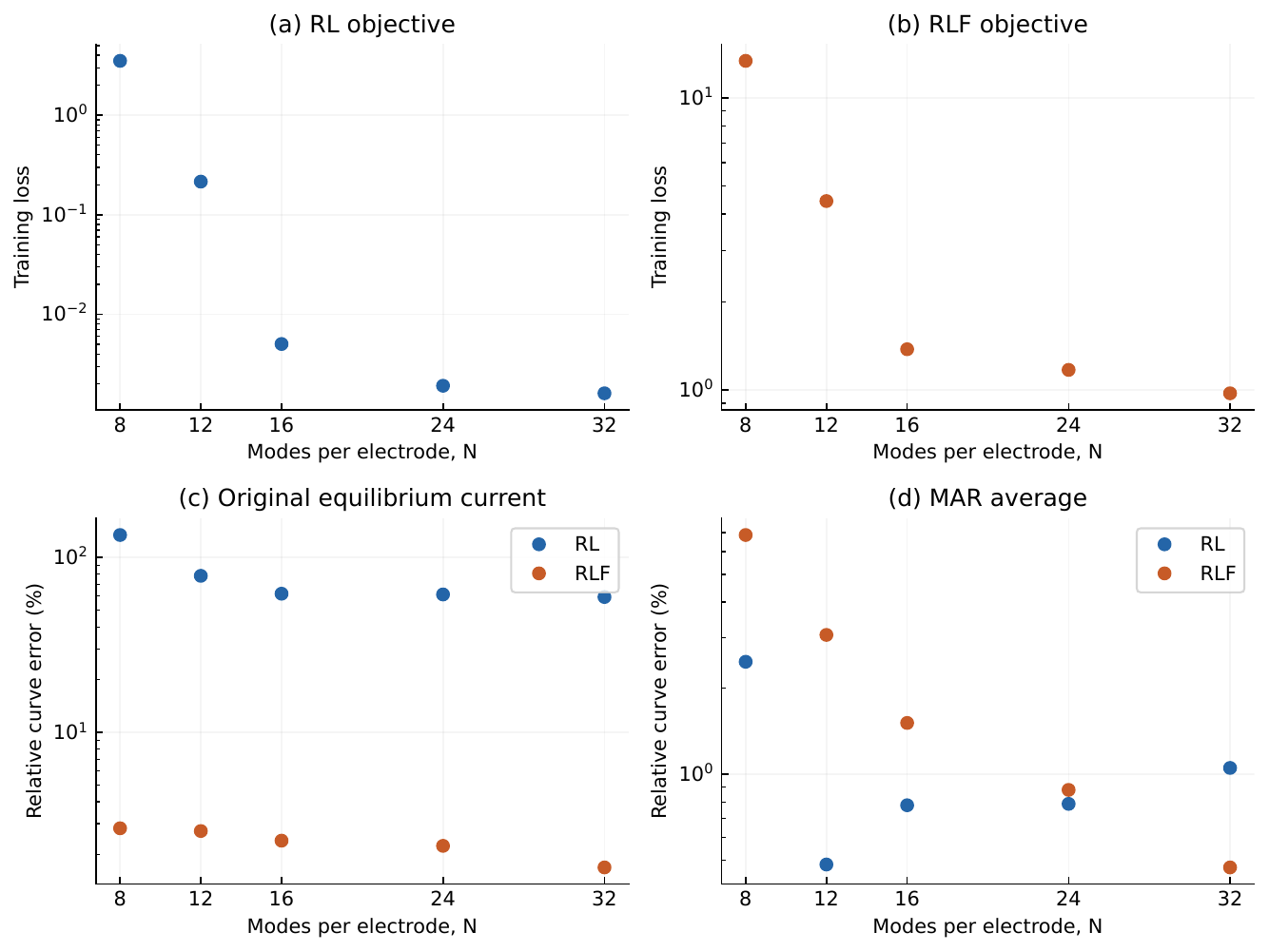}
\caption{Selected finite-bath examples at $N=8,12,16,24,32$. (a,b) Final training loss for RL and RLF, separately; the objectives differ by the FDT penalty. (c) Original steady-state CPR errors. (d) MAR-current errors from the same respective baths, against the matched Floquet reference on 100 voltages. The physical parameters and fitting budgets are fixed. Initial vectors vary with size and are listed in supplemental Table~\SIref{tab:sselected}; the examples were selected from multiple starts. Each marker represents one fitted bath; no interpolation between sizes is shown. The CPR sequences illustrate attainable improvement, not an initialization-independent or averaged convergence law.}
\label{fig:size}
\end{figure*}

Figure~\ref{fig:size} shows selected RL and RLF fits at $N=8,12,16,24,32$, with $g=3$ and the same stage limits. These examples have decreasing training loss and original CPR error within each objective. The RL CPR error decreases from 134.28\% to 59.33\%; the RLF error decreases from 2.820\% to 1.684\%. The lower RLF error throughout this sequence illustrates the value of the statistical constraint at these finite sizes. The two losses contain different terms, so their absolute values are shown on separate axes.

In the same RLF sequence, the MAR error decreases from 6.865\% at $N=8$ to 0.472\% at $N=32$. RL has smaller MAR errors at $N=8$--24 but remains inaccurate for the equilibrium current; its MAR errors are nonmonotonic across the displayed sizes. This comparison favors the statistical constraint for joint equilibrium and driven calculations, while retaining the tradeoff at smaller sizes.

For each displayed bath in Fig.~\ref{fig:size}, the CPR and MAR calculations use the same fitted gain and loss matrices. Their different responses to bath size show why increasing the representation and constraining statistics should be assessed together. The Supplemental Material provides the initial-vector labels and final losses needed to reproduce these sequences.

Larger baths increase both the fitting cost and the matrix operations in time propagation. The number of real optimized coefficients per electrode is 216, 468, 816, 1800 and 3168 at these five sizes. The propagated covariance dimension is $M=2+4N$; it grows from 34 to 130. These coefficients are fitted automatically from single-electrode targets. The manually chosen controls remain the size, sampling and residual weights. For standard-window propagation at $dt=0.04$, a 100-voltage curve takes approximately 6, 12, 21, 47 and 90 minutes at the five sizes, excluding fitting and refinement controls. These timings use the server specified in supplemental Sec.~\SIref{sec:sresources}. Stronger fitted damping can require a smaller explicit time step: the selected $N=8$ RL example uses $dt=0.0025$ and is correspondingly more expensive. That section gives the individual timing records.

At fixed $N=16$, the subgap weight $g$ changes the balance between equilibrium and driven accuracy. We test $g=1,3,10,30,90,300$ with FDT coefficients 20, retaining all three initializations at each weight. The lowest median MAR error occurs at $g=30$, whereas $g=3$ has the lower median CPR error of these two choices. Supplemental Table~\SIref{tab:sweights800} reports the complete comparison, which motivates $g=3$ as a working point for joint transport in this benchmark. All three of its baths are retained below.

The FDT coefficient has its own tradeoff at fixed $g=3$. Reducing both coefficients from 20 to 10 gives CPR errors of 2.53--3.31\% and MAR errors of 0.375--0.755\% for the same three initial vectors. Increasing them to 40 gives CPR errors of 1.09--4.10\% and MAR errors of 2.47--3.61\%. Thus a stronger penalty does not improve every current error or every initialization. Coefficient 20 keeps all three CPR errors below 2.5\% and MAR errors below 2\% in this comparison. Supplemental Table~\SIref{tab:spenalty} lists the individual results, including the zero-penalty controls.

\section{Equilibrium and real-time transport with one fitted bath}
\label{sec:joint}
\subsection{Stationary current and period-averaged MAR}
\begin{figure*}[t]
\centering\includegraphics[width=\linewidth,height=0.66\textheight,keepaspectratio]{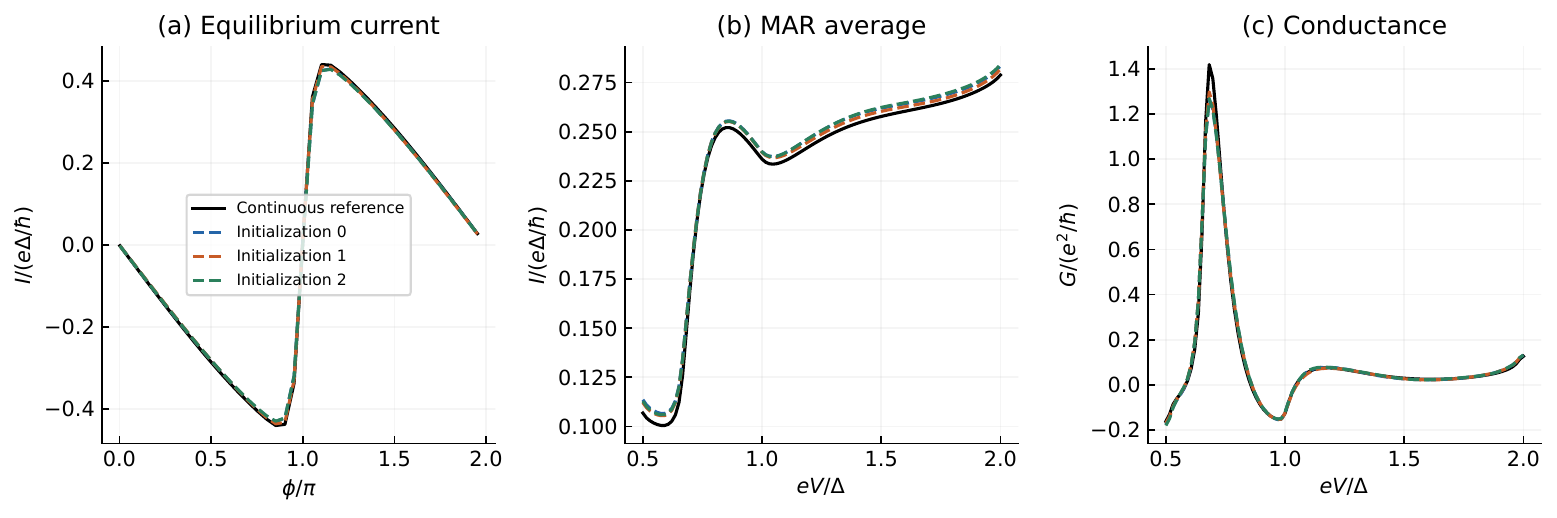}
\caption{Josephson and MAR transport from the same three $N=16$, $g=3$ RLF baths. Colors label initializations 0--2. The junction has $U=\epsilon_d=0$, $\Gamma_L=\Gamma_R=0.5\Delta$, $T=0.02\Delta$, $D=20\Delta$ and $\eta=0.001\Delta$. (a) Stationary Lindblad CPR versus the continuous-electrode equilibrium reference. (b) Propagated period-averaged current versus Floquet NEGF. (c) Conductances from the same-node gradients on 100 voltages in $[0.5,2]\Delta/e$. Black denotes the corresponding matched reference. MAR uses $t_s=225$, $dt=0.04$ and 12 Josephson periods, in units $\hbar=\Delta=1$.}
\label{fig:representative}
\end{figure*}

All three principal $g=3$ RLF fits with $N=16$ modes per electrode reproduce both transport regimes without bath-size or damping extrapolation. At $\epsilon_d=0$, their steady-state CPR errors are \GThreeCPRRange\% and MAR-current errors are \GThreeMARRange\% on $0.5\leq eV/\Delta\leq2$ (Fig.~\ref{fig:representative}). The corresponding 100-node conductance errors are 6.93--8.21\%. Each bath is unchanged across these calculations and the local-peak tests below.

The same covariance equation and current operator supply both results, with a fixed phase for the CPR and driven tunneling phases for MAR. Thus the joint fit yields a bath that can be used directly in both calculations. The larger conductance errors also show the sensitivity of numerical differentiation: a small whole-curve current error can leave more visible differences in its derivative.

\subsection{Resolved time-dependent current}
\begin{figure}[t]
\centering\includegraphics[width=\linewidth,height=0.66\textheight,keepaspectratio]{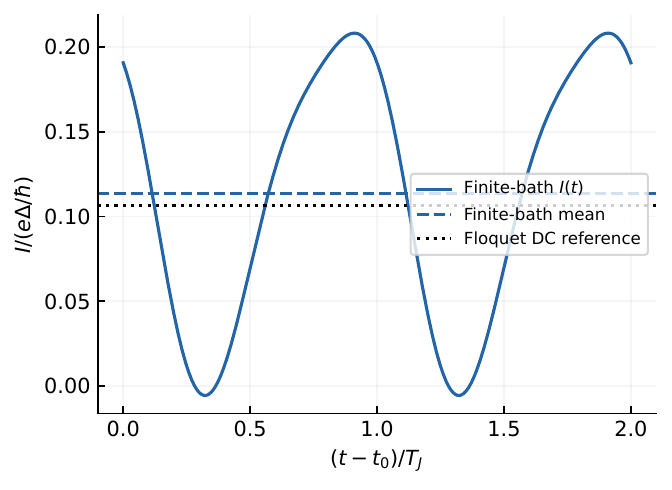}
\caption{Resolved periodic current for the principal RLF bath with $N=16$, initialization 0, at $eV/\Delta=0.5$. The physical parameters are those of Fig.~\ref{fig:representative}. The trace uses $t_s=450$, $dt=0.02$; $t_0$ is an integer multiple of $T_J$ in the recorded periodic regime. Horizontal lines give the finite-bath mean and matched Floquet DC reference. The latter checks the average and is not an instantaneous-waveform reference. The same current convention is used for the trace and mean.}
\label{fig:waveform}
\end{figure}

The finite-bath method supplies $I(t)$ directly, before a period average is formed. Figure~\ref{fig:waveform} resolves the periodic current for initialization 0 at $eV/\Delta=0.5$. It uses the unchanged bath that supplies Fig.~\ref{fig:representative}. The initial covariance is $f_T[H(0)]$, followed by the stated voltage drive. After the wait, the current oscillates with the Josephson period $T_J=\pi/V$.

Extending the wait from 225 to 450 changes the phase-aligned waveform by at most \WaveWaitChange\% of its peak; halving $dt$ changes it by \WaveStepChange\%. Adjacent periods differ by at most \WaveCycleChange\%. The refinement therefore resolves the finite-bath periodic waveform at the stated settings. Supplemental Sec.~\SIref{sec:stimewave} retains the raw bond currents, dot charge and waveform comparisons.

At this voltage, the finite-bath and continuum DC currents are $0.1136$ and $0.1068$ in units $e\Delta/\hbar$, a pointwise difference of 6.37\% evaluated from the unrounded values. This exceeds the full-curve MAR norm quoted above. The resolved trace demonstrates direct time evolution and numerical periodicity, while the continuum reference tests its DC component. Instantaneous continuum harmonics and arbitrary voltage-switching transients require separate benchmarks.

\subsection{Higher-order MAR structure}
\label{sec:marpeaks}
\begin{figure*}[p]
\centering\includegraphics[width=0.90\textwidth,height=0.66\textheight,keepaspectratio]{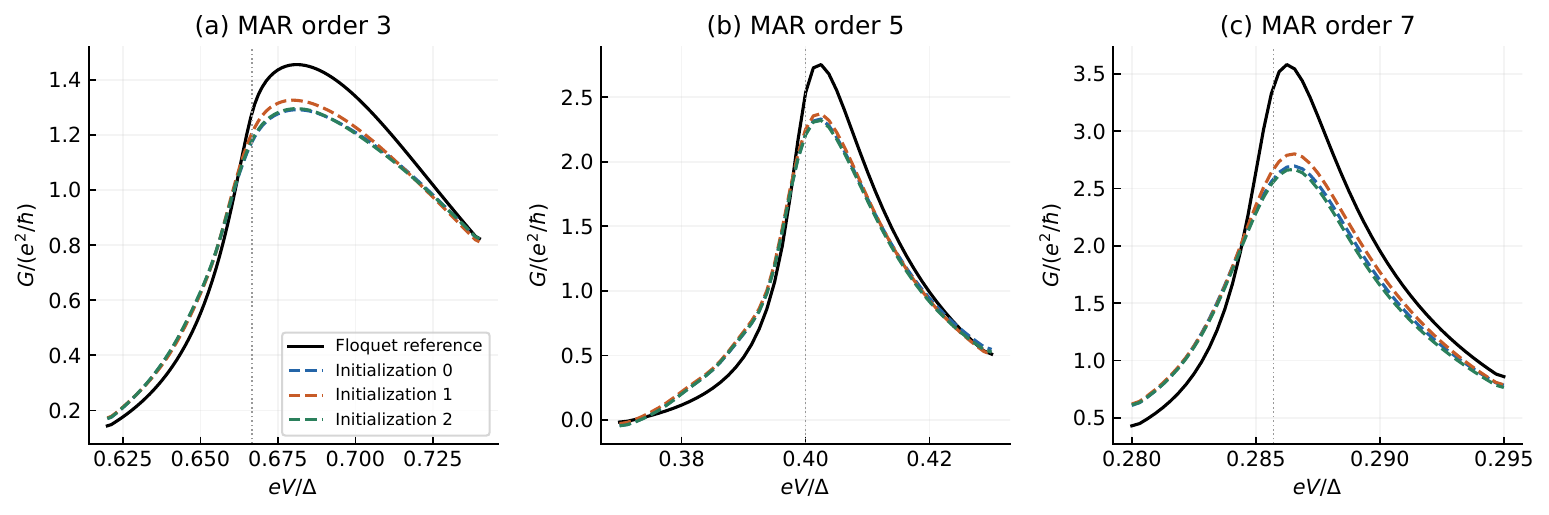}
\caption{Resolved MAR peaks from the same three RLF baths as Fig.~\ref{fig:representative}. (a--c) Conductance versus the matched Floquet reference; dotted lines mark nominal thresholds $eV/\Delta=2/n$. Both solvers use same-node gradients, with spacings 0.00125 for $n=3,5$ and 0.0003125 for $n=7$. Waits are 225 for $n=3,5$ and 1800 for $n=7$, followed by 12 Josephson periods at $dt=0.04$. The lines connect sampled conductances. All finite-bath peaks lie below the reference; each height error compares the sampled maximum within its own window.}
\label{fig:marpeaks}
\end{figure*}

The same baths resolve the third-, fifth- and seventh-order MAR conductance peaks, with positions close to the reference and heights increasingly suppressed at higher order (Fig.~\ref{fig:marpeaks}). Sampled position shifts are zero or $-0.00125$ for $n=3$, zero for $n=5$, and $+0.0003125$ for $n=7$, in $eV/\Delta$. The corresponding absolute relative height errors are \GThreePeakThreeRange\%, \GThreePeakFiveRange\% and \GThreePeakSevenRange\%; all finite-bath peaks lie below the reference.

These low-voltage tests are more demanding than the standard MAR window: the local-current errors rise to \GThreeLocalThreeRange\%, \GThreeLocalFiveRange\% and \GThreeLocalSevenRange\% for the three orders. The increasing height suppression exposes the remaining finite-bath limitations even when peak positions are resolved. Each window is differentiated separately using its own stated waiting time.

Nested voltage grids and local waiting-time and time-step refinements produce changes below the observed peak suppression. The final finite-bath voltage refinements change heights by at most 1.434\%, while the largest local waiting-time peak change is 0.545\%. Reference energy and sideband checks are performed independently. Supplemental Sec.~\SIref{sec:sgthreepeaks} reports the settings and all nine peak comparisons. These checks support a finite-bath interpretation of the remaining discrepancy at the sampled resolution.

\section{Reuse at nonzero dot levels}
\label{sec:detuning}
\begin{figure*}[p]
\centering\includegraphics[width=0.85\linewidth,height=0.66\textheight,keepaspectratio]{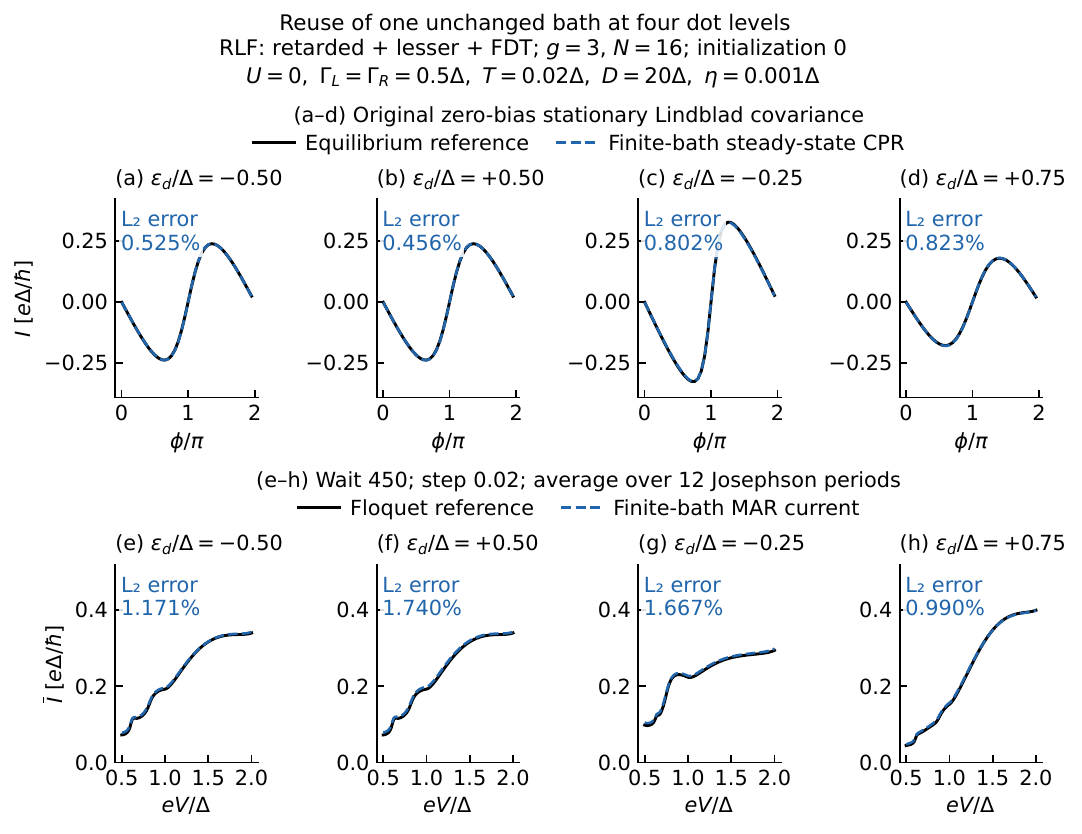}
 \caption{One unchanged superconducting bath at four nonzero dot levels. RLF $g=3$, $N=16$ per electrode, initialization 0; $U=0$, $\Gamma_L=\Gamma_R=0.5\Delta$, $T=0.02\Delta$, $D=20\Delta$, $\eta=0.001\Delta$. Columns specify $\epsilon_d/\Delta$. (a--d) Finite-bath steady-state CPR from the stationary Lindblad covariance versus the equilibrium Green-function reference on 40 phases. (e--h) Time-evolved MAR DC current versus Floquet NEGF on 100 voltages in $[0.5,2]\Delta/e$. Black is the matched continuous-electrode reference; blue dashed is the fixed bath. Insets give relative current-curve $L_2$ errors. MAR uses $(t_s,dt)=(450,0.02)$ and 12 Josephson periods; numerical refinements are given in supplemental Sec.~\SIref{sec:sdetuning}.}
 \label{fig:detuning}
\end{figure*}

A gate-induced shift of the dot level changes the junction response while leaving the electrode hybridization unchanged. Figure~\ref{fig:detuning} demonstrates this reuse at $\epsilon_d/\Delta=-0.5,+0.5,-0.25,+0.75$, using the fixed $g=3$, initialization-0 bath and matched continuum references.

The reused bath gives steady-state CPR errors of 0.456--0.823\% and MAR-current errors of 0.990--1.740\%; conductance-curve errors are 4.35--6.95\%. The currents remain accurate as the dot level changes, demonstrating that a new electrode fit is unnecessary for these four device settings. Complete-curve numerical refinements are reported in supplemental Sec.~\SIref{sec:sdetuning}.

The matched reference is symmetric between $\epsilon_d=\pm0.5\Delta$. The finite-bath MAR curves retain this symmetry to within 0.701\% in relative norm, quantifying the residual asymmetry of the fixed finite bath.

\section{Discussion}
\label{sec:discussion}\label{sec:mechanism}\label{sec:usable}
The joint fit provides a compact electrode representation for real-time superconducting transport. Equilibrium CPR and constant-bias MAR test its accuracy: with 16 modes per electrode, the same fitted matrices give few-percent current-curve errors over the tested ranges and resolve high-order MAR peaks. The paired comparisons and equilibrium reconstruction explain why statistical consistency matters when choosing a bath for both regimes.

The construction combines greater fitting freedom with a constraint on statistics. Coupled Hamiltonian and dissipation matrices provide more coefficients at a given mode count, while the FDT penalty changes how accuracy is allocated between response and occupations. The compact propagated bath consequently has more fitted coefficients than a modewise bath of the same size. Related studies explain a source of statistical mismatch in thermal mode driving \citep{schwarz2016lddl,gruss2016relaxation,wojtowicz2021anomalies}. A mode driven toward $f_T(\epsilon_k)$ carries that fixed occupation factor across its broadened spectral line. Equilibrium instead requires the frequency-dependent factor $f_T(\omega)$. For the coupled matrix baths used here, fixed-response equilibrium reconstruction tests the statistical contribution directly. These controls do not identify a unique microscopic origin for every optimized bath's mismatch or establish that all alternative fitting strategies need the same penalty.

Our previous real-axis study \citep{zhou2026realaxis} used a Lorentzian convolution model to describe damping-induced MAR peak suppression and infer the amplitudes as numerical damping approached zero. Here, the coupled baths fitted jointly to retarded and lesser targets with an FDT penalty resolve the third-, fifth- and seventh-order peaks directly from time evolution. Each has 16 modes per electrode and also supplies an accurate equilibrium CPR, without bath-size or damping extrapolation or peak-height correction. This is a direct finite-bath result against a reference with the target's finite bandwidth and broadening $\eta$. Residual peak-height suppression increases with MAR order, reaching \GThreePeakSevenRange\% at $n=7$.

For an electrode representation used in stationary and driven calculations, these benchmarks support fitting retarded and lesser kernels with a statistical penalty and validating both transport regimes. The coefficient choices remain specific to the tested problem: at smaller sizes or different weights, improved CPR accuracy can cost MAR accuracy. Validation therefore includes spectral and statistical residuals and both current regimes.

The numerical benchmarks use $U=0$, a rigid BCS gap, fixed electrode temperature and bandwidth, and finite $\eta$. The dot-level tests support reuse at the four specified values without refitting. Whole-curve accuracy does not imply a pointwise current bound, and accurate DC transport does not by itself validate instantaneous continuum harmonics. Higher-order peak heights are suppressed even when the peak positions are resolved. Interacting dots, nonperiodic driving protocols, detuned low-voltage peaks and the $\eta\to0$ limit require additional benchmarks. An interacting application would further require an impurity solver and an assessment of its error, as in AMEA \citep{dorda2014amea,dorda2017optimized}.

\section{Conclusion}
\label{sec:conclusion}
We developed a compact superconducting electrode representation for direct time propagation by jointly fitting retarded and lesser hybridizations with an explicit FDT penalty. Coupled bath modes and positive-semidefinite gain/loss matrices allow spectral response and electronic statistics to be optimized together. The covariance equation does not assume a periodic drive. We assess the fitted electrodes using equilibrium CPR and constant-bias MAR benchmarks.

Three baths with 16 modes per electrode give equilibrium CPR errors of \GThreeCPRRange\% and MAR average-current errors of \GThreeMARRange\% over $0.5\leq eV/\Delta\leq2$. They resolve third-, fifth- and seventh-order MAR conductance peaks without bath-size or damping extrapolation. Sampled peak positions agree with the matched Floquet reference within one local grid spacing, while peak-height suppression increases with order. Direct propagation resolves the periodic current, and one bath is reused at four shifted dot levels. Paired fits and equilibrium reconstruction explain the role of statistics in this joint accuracy, while size and weight comparisons delimit the tested tradeoffs.

\section*{Data availability}
The data and code supporting the principal results are available in Zenodo (version 1.0.0) \citep{zhou2026data} at \url{https://doi.org/10.5281/zenodo.24652137}. The reproducibility archive is organized by the claims and figures of this article. It includes fitted bath matrices, exact initial vectors, current arrays, figure-generation scripts and numerical verification routines.

\section*{Conflicts of interest}
The authors declare no conflict of interest.

\section*{AI Use Disclosure}
OpenAI GPT Image was used to generate the schematic illustrations in Fig.~\ref{fig:model}. OpenAI Codex assisted with code implementation and organization. The authors are responsible for the final verification of the code and checking of the numerical results.

\bibliography{references}
\end{document}


\title{Supplemental Material for\texorpdfstring{\\}{: }Statistical consistency of finite baths for equilibrium and real-time Josephson transport}
\author{Ruixin Zhou}
\author{Yiyan Wang}
\author{Bing Dong}
\email{bdong@sjtu.edu.cn}
\affiliation{Key Laboratory of Artificial Structures and Quantum Control, Ministry of Education, Department of Physics and Astronomy, Shanghai Jiaotong University, Shanghai, China}
\maketitle
\section{Parameters and identification of the displayed baths}
\label{sec:sparameters}\label{sec:srepro}
This supplement specifies the data and protocols used in the main figures. RL denotes a joint retarded--lesser fit; RLF includes the fluctuation--dissipation theorem (FDT) penalty. The principal transport results use the same three $N=16$, $g=3$ RLF baths throughout. Their RL controls share the same initial vectors within each pair. A separate RL/RLF pair at $N=32$ also shares its initial vector. The bath-size examples use the individual initializations in Table~\ref{tab:sselected}. These labels distinguish optimized baths that have the same size and penalty coefficients but different initial vectors.

\begin{table}[htbp]
\centering
\caption{Physical and fitting parameters shared by the principal results. Energies use $\Delta=1$, times use $\hbar/\Delta$, and currents use $e\Delta/\hbar$. $D$, $W$ and the frequency-node count have distinct meanings.}
\label{tab:sparameters}
\begin{tabular}{lll}
\toprule Quantity & Value & Meaning\\\midrule
$U$ & 0 & Noninteracting dot\\
$\epsilon_d/\Delta$ & 0; $-0.5,+0.5,-0.25,+0.75$ for reuse & Dot level\\
$\Gamma_L/\Delta,\Gamma_R/\Delta$ & $0.5,0.5$ & Normal-state hybridization scales\\
$T/\Delta$ & 0.02 & Electrode temperature\\
$D/\Delta$ & 20 & Normal-state electrode half-bandwidth\\
$\eta/\Delta$ & 0.001 & Electrode-only broadening\\
$W/\Delta$ & 3 & Main fitting half-window\\
Training interval & $[-5.1,5.1]\Delta$ & Main window plus tails\\
$N_\omega$ & 600 & Training nodes\\
$g$ & 3 & Subgap retarded/lesser importance\\
$w_<$ & 1 & Lesser residual coefficient\\
$(\lambda_d,\lambda_a)$ & $(0,0)$ RL; $(20,20)$ RLF & FDT residual coefficients\\
$\varepsilon_r$ & $10^{-6}$ & Spectral denominator regularizer\\
$B/\Delta$ & $0.03\leq|\omega|/\Delta\leq0.8$ & FDT penalty/validation band\\
\bottomrule
\end{tabular}
\end{table}

The exact training nodes, quadrature weights and sampled target are retained with the numerical data. The target was generated with 40001 normal-state integration points. Its doubled-grid check and analytic-kernel comparison are described in Sec.~\ref{sec:stime}. Training importance is 1 in $[-W,W]$, 0.1 outside, and multiplied by $g$ at $|\omega|<0.98\Delta$. The 600 training nodes are uniformly spaced, with $q_j=1$ and total weight 600. The FDT rows receive $\sqrt{q_j}$ but no factor $\sqrt{s_j}$. This distinction is needed to reproduce the objective.

A bath record contains the symmetric normal and pairing blocks $E,D_m$, the hopping vector $v$, and positive-semidefinite loss/gain matrices $\Gamma_1,\Gamma_2$. The complete fitted parameter vector and original initial vector are also retained. Supplying the actual vectors avoids dependence on reproducing a base fit from a seed alone. Matrix arrays are stored without decimal truncation; the printed scalar parameters identify the calculation, while the arrays define the bath used in propagation.

\begin{table}[htbp]
\centering
\caption{Numerical protocols for the displayed currents. Every average spans 12 Josephson periods after the wait. Fine step/wait settings are numerical controls of a fixed bath, not new fits. The selected $N=8$ RL example uses step 0.0025, with controls at 0.0025 and 0.00125.}
\label{tab:sprotocols}
\begin{tabular}{llll}
\toprule Observable & Sampling & Wait $t_s$ & Step $dt$\\\midrule
Equilibrium CPR & 40 fixed phases & Stationary solve & ---\\
Standard MAR & 100 voltages, $[0.5,2]\Delta/e$ & 225 & 0.04\\
MAR controls & Voltage indices 1,50,100 & 450 & 0.04 and 0.02\\
Displayed waveform & $eV/\Delta=0.5$ & 450 & 0.02\\
Third/fifth peaks & $[0.62,0.74]$, $[0.37,0.43]\Delta/e$ & 225 & 0.04\\
Seventh peak & $[0.280,0.295]\Delta/e$ & 1800 & 0.04\\
Four-level reuse & 100 voltages at each level & 450 & 0.02\\
\bottomrule
\end{tabular}
\end{table}

The 40 phase nodes have spacing $2\pi/40$ and first phase approximately $0.009817477$. The 100 standard voltage nodes include 0.5 and 2. Exact phase and voltage arrays are supplied. The local peak windows contain 97, 49 and 49 nodes; the final spacings are 0.00125, 0.00125 and 0.0003125 in $eV/\Delta$.

Postprocessing uses the supplied current and hybridization arrays. Recomputing transport uses the corresponding fitted matrices and continuum references. Refitting additionally requires the saved initial vectors, residual definitions, parameter packing and optimizer settings in Sec.~\ref{sec:sresources}.

\section{Conventions and residual metrics}
\label{sec:sconventions}

\subsection{Physical constraints and independent residuals}
Each electrode is represented by a finite bath of coupled modes with Lindblad gain and loss. Subscripts $\disc$ and $\tar$ denote discretized-bath and continuum-target quantities, respectively.
The real zero-phase parameterization uses symmetric $E,D_m$, real $v$ and lower-triangular $L_2$. Thus the per-electrode real parameter count is
\begin{equation}
 \frac{N(N+1)}{2}+\frac{N(N+1)}{2}+N+
 \frac{(2N)(2N+1)}{2}=3N(N+1).
 \label{eq:scount}
\end{equation}
The particle--hole matrix $Y$ gives $\Gamma_1=Y\Gamma_2Y^T$, with $\Gamma_2=L_2L_2^T$. At zero phase, $h_b$ and total damping are real symmetric, so the retarded kernel is complex symmetric. Six real retarded residual rows represent the real/imaginary parts of $11,22,12$. The lesser hybridization is represented by the Hermitian matrix $-i\Lambda^<$, whose four real rows are real $11,22$ and real/imaginary $12$; $\Lambda^<$ itself is anti-Hermitian. In both cases $21$ is dependent, with $\Lambda^R_{21}=\Lambda^R_{12}$ and $\Lambda^<_{21}=-(\Lambda^<_{12})^*$. The training norm consequently differs from the full Frobenius norm used in validation. Positivity, Nambu symmetry, causality, spectral closure and stability are checked on output, rather than inferred from a small loss.

The fluctuation--dissipation theorem (FDT) requires $\Lambda^<=i f_TA$, where $A=i(\Lambda^R-\Lambda^A)$ and $f_T$ is the Fermi function. The finite-bath defect is $K=-i\Lambda^<_\disc-f_TA_\disc$. Its four real residual rows have the same independent content as the lesser rows. Their diagonal normalization uses $A_{ii}+\varepsilon_r$; the anomalous normalization uses the geometric scale of the two diagonal spectra with floor $\varepsilon_r^2$. All blocks receive $\sqrt{q_j}$ row weights. Only retarded and lesser blocks receive $\sqrt{s_j}$, and the lesser rows additionally receive $w_<=1$. FDT penalty coefficients are 0 or 20 in the controlled study. This last coefficient is squared in the objective; it is not a factor 20 on an already-squared loss.

\subsection{Phase and current conventions}
Changing the particle/hole hopping convention from $(+,+)$ to $(+v,-v)$ reverses the anomalous kernel entries. The two $\tau_z$ factors in the main target equation include that conversion. Static electrodes have $\phi_L=\phi/2,\phi_R=-\phi/2$, with the bath Hamiltonian and both dissipators rotated together. Driven calculations keep zero-phase bath blocks and put the phase into hopping only.

Two finite-bath CPR calculations are used. Here $H$ is the full-junction Nambu Hamiltonian and $\Gamma_{\mathrm{tot}}=\Gamma_{1,\mathrm{full}}+\Gamma_{2,\mathrm{full}}$ is its total damping matrix. The \emph{finite-bath steady-state CPR}, $I_{\mathrm{ss}}$, uses the stationary Lindblad covariance $C_{\mathrm{ss}}$ with the original $H,\Gamma_{\mathrm{tot}},\Gamma_{2,\mathrm{full}}$. The \emph{reconstructed CPR}, $I_{\mathrm{rec}}$, uses the equilibrium spectral covariance $C_{\mathrm{rec}}$ at fixed $H,\Gamma_{\mathrm{tot}}$, retaining the complete retarded response. Each is compared with the \emph{equilibrium reference CPR} for continuous electrodes at the stated parameters. Unqualified finite-bath CPR errors below mean steady-state CPR errors. The covariance and rate conventions follow quadratic open-system constructions \citep{schwarz2016lddl,barthel2022quadratic}.

For the implemented particle hoppings, $H_{d,Lk}=v_ke^{iVt/2}$ and $H_{d,Rk}=v_ke^{-iVt/2}$. Fourier transformation of the two-time normal kernel gives the energy arguments $\omega+V/2$ on the left and $\omega-V/2$ on the right. Thus $V=\mu_R-\mu_L>0$, and the positive driven transport axis is right to left. The static CPR axis remains left to right with $\phi=\phi_L-\phi_R$; both steady-state and reconstructed CPRs use this identical operator/phase convention. In the Floquet code the labels are exchanged: $L_F=R$, $R_F=L$, with $\mu_{L_F}=+V/2$ and $\mu_{R_F}=-V/2$. Its anomalous phase label also has the opposite sign to the target's upper-right Nambu entry. Both initial phases are zero in the present symmetric-electrode DC calculations. This explicit translation, rather than a fitted sign, relates the two implementations.

The MAR output uses $I=-I_{\mathrm{raw}}$, where $I_{\mathrm{raw}}=(\overline I_L+\overline I_R)/2$ in the stated left/right convention. All current comparisons use this fixed reporting direction.

\subsection{Common-band statistical diagnostics}
Within $B=\{0.03\leq|\omega|/\Delta\leq0.8\}$,
\begin{equation}
 E_{K,B}^{\mathrm{abs}}=
 \left[\frac{1}{N_B}\sum_{j\in B}\|K_j\|_F^2\right]^{1/2},
 \qquad
 E_{A_\disc,B}^{\mathrm{abs}}=
 \left[\frac{1}{N_B}\sum_{j\in B}\|A_{\disc,j}\|_F^2\right]^{1/2}.
 \label{eq:sabs}
\end{equation}
The target spectral root-mean-square (RMS) is defined analogously. These absolute quantities have hybridization units and use every point in $B$, without a finite-bath spectral mask. The target-relative lesser error is $\|\delta\Lambda^<\|_{F,B}/\|\Lambda^<_\tar\|_{F,B}$, where $\delta\Lambda^<=\Lambda^<_\disc-\Lambda^<_\tar$. By contrast, the internal FDT statistic first forms $\|K_j\|_F/\|A_{\disc,j}\|_F$ at each resolved frequency, then takes its RMS. Its mask is $\|A_{\disc,j}\|_F>10^{-8}$, with coverage recorded. None of these quantities can be substituted for another merely because they share the same frequency band.

\section{Initial vectors, fitting protocol and selected size examples}
\label{sec:sresources}
\subsection{Principal transport and paired comparisons}
The principal RLF baths have $N=16$, $g=3$ and labels $s=0,1,2$. The corresponding RL controls share their exact initial vectors and fitting budgets. A modewise $N=12$ base supplies the starting reservoir. Four modes are appended with equal hoppings whose combined vector norm is 0.03 times the base hopping-vector norm. The inherited hoppings are scaled by $\sqrt{1-0.03^2}$, preserving the total norm before the subsequent Gaussian perturbation. The seed convention is $260904000+1000N+100s$. Label 0 is unperturbed; labels 1 and 2 use relative Gaussian amplitude 0.02 and absolute amplitude 0.005. The archived initial vectors specify the starts used for the reported baths.

The initial gain factor uses a Cholesky shift
\begin{equation}
 \delta=10^{-12}\max[\Tr(\Gamma_2)/(2N),1].
 \label{eq:schol}
\end{equation}
After the initial packing, each stage passes its vector directly to the next stage. Repacking the gain matrix between stages would alter this continuation and is not part of the protocol.

\begin{table}[htbp]
\centering
\caption{Common optimization limits. Limits are function evaluations/iterations; the final extension also stops explicitly at iteration 800. Even and odd identify columns of the factor $L_2$, not physical occupations.}
\label{tab:sbudgets}
\begin{tabular}{lll}
\toprule Stage & Active parameters & Evaluations / iterations\\\midrule
1 & Even columns of $L_2$ & 331 / 100\\
2 & $E,D_m,v$ & 331 / 100\\
3 & Odd columns of $L_2$ & 331 / 100\\
4 & All parameters & 661 / 199\\
5 & All parameters, continuous extension & 3000 / 800\\
\bottomrule
\end{tabular}
\end{table}

The solver is MATLAB \texttt{lsqnonlin}, trust-region-reflective, with an analytic Jacobian, no additional box bounds, and function/step tolerances $10^{-14}$. The factorization imposes gain/loss positivity. Before each stage, up to 40 active parameter components are checked by forward differences with step $10^{-6}$; the relative Jacobian discrepancy must be below $10^{-3}$. The extension retains the solver state between checkpoints. Its callback exit flag $-1$ denotes the intended iteration stop. It does not mean tolerance convergence, nor does it by itself indicate a failed fit.

\subsection{Selected size examples}
The size examples use $N=8,12,16,24,32$ and the initial-vector labels in Table~\ref{tab:sselected}. The unperturbed bases at $N=8$ and 12 are separate modewise baths; the $N=16$ base is the expansion described above. For $N=24,32$, the same $N=12$ base is expanded using the same hopping-norm fraction 0.03. Each packed base vector $x_b$ is perturbed according to
\begin{equation}
 x=x_b\odot(1+0.02\,\xi)+0.005\,\zeta,
 \qquad \mathrm{seed}=202611220+100N+s,
 \label{eq:sseed}
\end{equation}
where $\xi,\zeta$ are consecutive standard-normal arrays generated by MATLAB's \texttt{twister}. The same vector is used whenever an RL and RLF fit have the same $(N,s)$. The pairs at $N=12$ and 16 in the selected size sequence use different labels and are not shared-start controls.

The displayed examples were selected from multiple initializations to illustrate decreasing loss and CPR error within each objective. They are individual reproducible solutions, not means or a claim that every initialization converges monotonically. The fitting loss itself contains no current data. The original matrices and the initial vectors are retained for each displayed solution, together with their SHA-256 identifiers in the data manifest.

\begin{table}[htbp]
\centering
\caption{Initializations and errors for the selected bath-size examples. Loss is the actual objective for that row; RL and RLF losses contain different terms. CPR and MAR errors are relative full-curve norms in percent, using the original fitted bath. Each MAR entry uses the same matrices as its CPR entry.}
\label{tab:sselected}
\begin{tabular}{rrlrrr}
\toprule $N$ & Objective & $s$ & Loss & CPR (\%) & MAR (\%)\\\midrule
8 & RL & 3 & 3.51195 & 134.2779 & 2.4732 \\
12 & RL & 3 & 0.215311 & 78.4099 & 0.4833 \\
16 & RL & 4 & 0.00504558 & 61.9654 & 0.7788 \\
24 & RL & 3 & 0.00192133 & 61.3532 & 0.7874 \\
32 & RL & 4 & 0.00161405 & 59.3256 & 1.0519 \\
8 & RLF & 3 & 13.3725 & 2.8200 & 6.8648 \\
12 & RLF & 5 & 4.42815 & 2.7199 & 3.0706 \\
16 & RLF & 3 & 1.37721 & 2.3957 & 1.5110 \\
24 & RLF & 3 & 1.17029 & 2.2372 & 0.8814 \\
32 & RLF & 4 & 0.973161 & 1.6839 & 0.4720 \\
\bottomrule
\end{tabular}
\end{table}

The initial seeds for a given $(N,s)$ follow Eq.~\eqref{eq:sseed}; exact vectors take precedence over rounded parameters or a reconstructed base fit. A global least-squares minimum would be nonincreasing in a nested representation if the objective stayed fixed and each smaller solution could be embedded exactly. Finite-budget local optimization need not attain those minima. Moreover, CPR and MAR errors depend on the device response as well as the electrode residuals, so even a monotone global minimum would not guarantee monotone current errors.

\subsection{Weight sensitivity and computational cost}
The supplementary weight comparison holds $N=16$, $N_\omega=600$, $W=3\Delta$, $w_<=1$ and both FDT coefficients at 20. It uses $g=1,3,10,30,90,300$, with all three principal initializations at each weight and the stage limits of Table~\ref{tab:sbudgets}. Table~\ref{tab:sweights800} reports medians over those three outputs. This comparison changes the importance of subgap retarded/lesser residuals while retaining the FDT coefficient.

\begin{table}[htbp]
\centering
\caption{Three-initialization median errors (\%) in the fixed-budget RLF subgap-weight comparison. Retarded and lesser errors use full Nambu matrices on $[-3,3]\Delta$. FDT is the internal normalized band RMS. CPR, MAR and conductance use matched continuum references; all three outputs enter each median.}
\label{tab:sweights800}
\begin{tabular}{rrrrrrr}
\toprule $g$ & Retarded & Lesser & FDT & CPR & MAR & $dI/dV$\\\midrule
1 & 9.111 & 9.407 & 0.337 & 3.554 & 1.898 & 7.253 \\
3 & 8.808 & 8.449 & 0.314 & 2.297 & 1.837 & 8.100 \\
10 & 10.015 & 9.809 & 0.497 & 5.305 & 1.110 & 8.281 \\
30 & 11.502 & 11.580 & 0.678 & 4.712 & 0.947 & 9.941 \\
90 & 13.342 & 12.804 & 0.819 & 4.803 & 1.421 & 15.712 \\
300 & 13.548 & 14.060 & 1.091 & 4.935 & 2.122 & 14.675 \\\bottomrule
\end{tabular}
\end{table}

The weight comparison motivates $g=3$ for joint-current accuracy within the tested budget, although $g=30$ has the lowest median MAR error. The main local-peak and detuning calculations use the $g=3$ baths without further fitting.

The explicit FDT coefficients are also varied at fixed $g=3$, with $\lambda_d=\lambda_a=0,10,20,40$. All four choices share the same three exact initial vectors and the stage limits of Table~\ref{tab:sbudgets}. The zero and 20 rows are the principal paired comparisons; the 10 and 40 rows are additional fits with unchanged physical parameters. Their standard-window MAR curves have the same waiting/step controls. All twelve results pass the recorded numerical checks.

\begin{table}[htbp]
\centering
\caption{FDT-coefficient sensitivity at $N=16$, $g=3$, with shared initializations. FDT is the normalized band RMS; CPR and MAR are original-current relative curve errors. The FDT, CPR and MAR columns are percentages. The coefficient multiplies residual rows, so its square enters the loss.}
\label{tab:spenalty}
\begin{tabular}{rrrrr}
\toprule $\lambda_d=\lambda_a$ & $s$ & FDT & CPR & MAR\\\midrule
0 & 0 & 24.323 & 80.171 & 0.663 \\
0 & 1 & 21.532 & 70.478 & 0.731 \\
0 & 2 & 21.549 & 72.065 & 0.705 \\
10 & 0 & 0.458 & 2.532 & 0.375 \\
10 & 1 & 0.620 & 3.315 & 0.623 \\
10 & 2 & 0.711 & 2.642 & 0.755 \\
20 & 0 & 0.325 & 2.297 & 1.837 \\
20 & 1 & 0.284 & 1.376 & 1.354 \\
20 & 2 & 0.314 & 2.403 & 1.875 \\
40 & 0 & 0.225 & 4.103 & 3.613 \\
40 & 1 & 0.169 & 1.088 & 2.466 \\
40 & 2 & 0.238 & 1.614 & 2.773 \\\bottomrule
\end{tabular}
\end{table}

Increasing the penalty lowers the normalized FDT statistic across these fits, but the current errors do not follow a common monotone ordering. Coefficient 10 favors the driven average, whereas 40 produces larger MAR discrepancies and a wider CPR spread. Coefficient 20 provides the stated joint-current accuracy for all three principal baths at this physical target and optimization budget.

Calculations use MATLAB R2026a Update 3 on an Intel Xeon E5-2666 v3 at 2.90 GHz, with one computational thread per process and up to six independent workers. Per-bath elapsed times are supplied in the numerical records. At $dt=0.04$, the cost of a standard 100-voltage MAR curve is approximately 6, 12, 21, 47 and 90 minutes for $N=8,12,16,24,32$. The selected $N=8$ RL bath needs step 0.0025 and a substantially longer propagation. Fitting, propagation controls and independent continuum references are additional tasks. These timings are observed elapsed durations on this server, not asymptotic estimates or operating-system CPU-hour measurements.

\section{Component-resolved fits, FDT consistency and regional errors}
\label{sec:scomponents}
All figures in this section use the principal superconducting RLF $g=3$, $N=16$, initialization-0 bath, fitted with the five-stage protocol in Table~\ref{tab:sbudgets}. The six real retarded functions and four real lesser functions are shown independently, with target comparisons and signed residuals. At zero phase, $\Lambda^R_{21}=\Lambda^R_{12}$ and $\Lambda^<_{21}=-(\Lambda^<_{12})^*$; no equality of the finite-bath diagonals at the same frequency is assumed. Full-window plots use all 24007 validation nodes on $[-3,3]\Delta$. Subgap plots restrict the data before scaling, so external peaks do not set their ordinate ranges.

\subsection{Full-window components and internal FDT defect}
\begin{figure}[tbp]
 \centering\includegraphics[width=\linewidth,height=0.70\textheight,keepaspectratio]{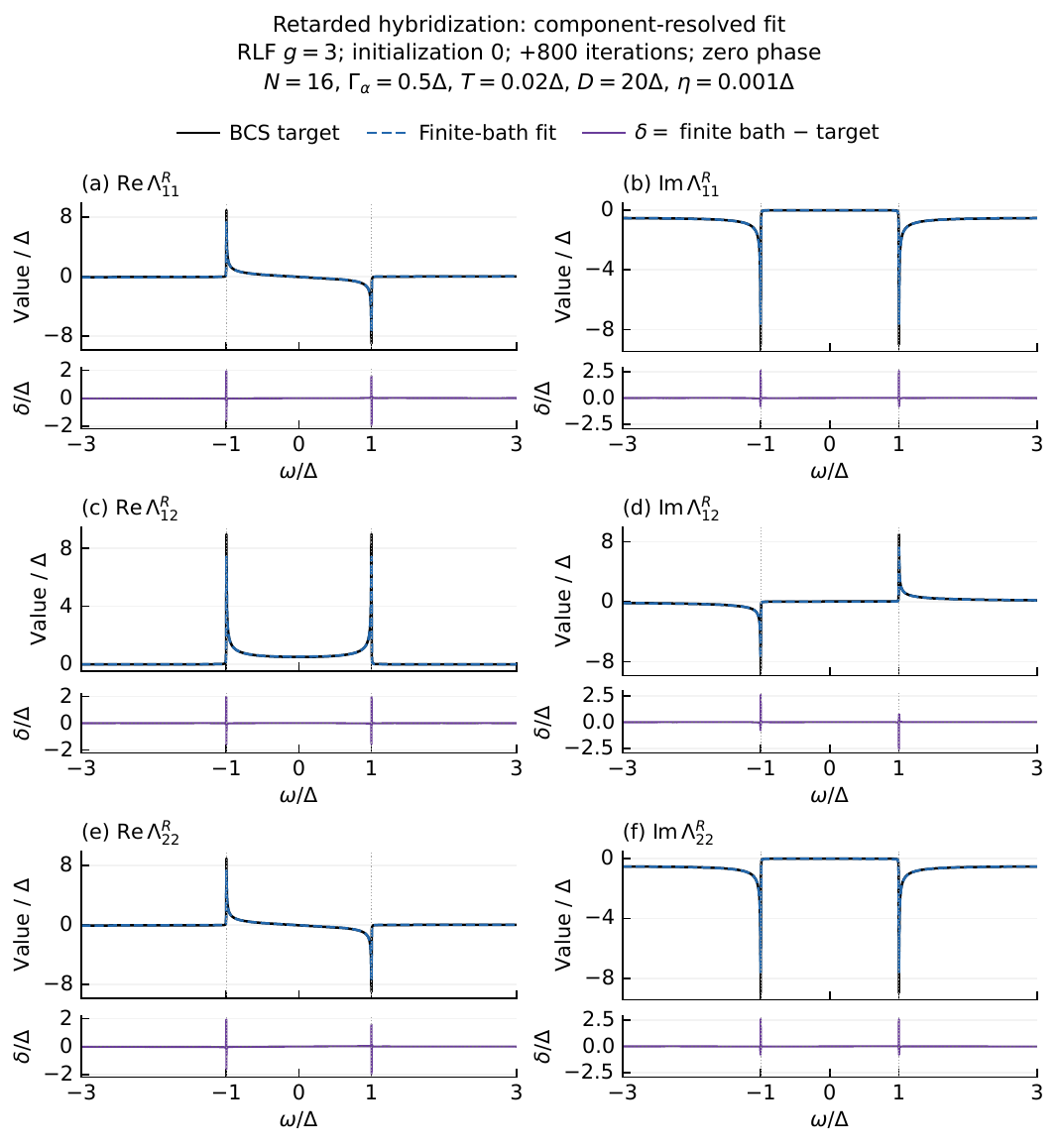}
 \caption{Component-resolved retarded hybridization of the superconducting RLF $g=3$ bath, initialization 0: $N=16$ modes per electrode, $\Gamma_\alpha=0.5\Delta$, $T=0.02\Delta$, $D=20\Delta$, $\eta=0.001\Delta$, zero electrode phase. Rows give $11,12,22$; left/right columns give real/imaginary parts of $\Lambda^R$. Within each lettered panel, the upper axis compares the continuous BCS target (black solid) with the finite-bath fit (blue dashed); the attached lower axis gives the signed difference $\delta=\disc-\tar$ of that same real component (purple), with zero dotted horizontally. Values and residuals have units $\Delta$; vertical dotted lines mark $\omega=\pm\Delta$. No different matrix elements share an axis. All 24007 validation nodes on $[-3,3]\Delta$ are used without smoothing. Complex symmetry gives $\Lambda^R_{21}=\Lambda^R_{12}$, not a conjugation relation; the finite-bath diagonals need not coincide. The full-matrix relative error is \GThreeR\%. Subgap magnifications are shown in Figs.~\ref{fig:sallr} and \ref{fig:sallless}; componentwise and full-matrix regional errors are given in Tables~\ref{tab:scomponenterrors} and \ref{tab:skernelregions}. The same bath is used in the main current and detuning figures.}
 \label{fig:sfullr}
\end{figure}

\begin{figure}[tbp]
 \centering\includegraphics[width=\linewidth,height=0.70\textheight,keepaspectratio]{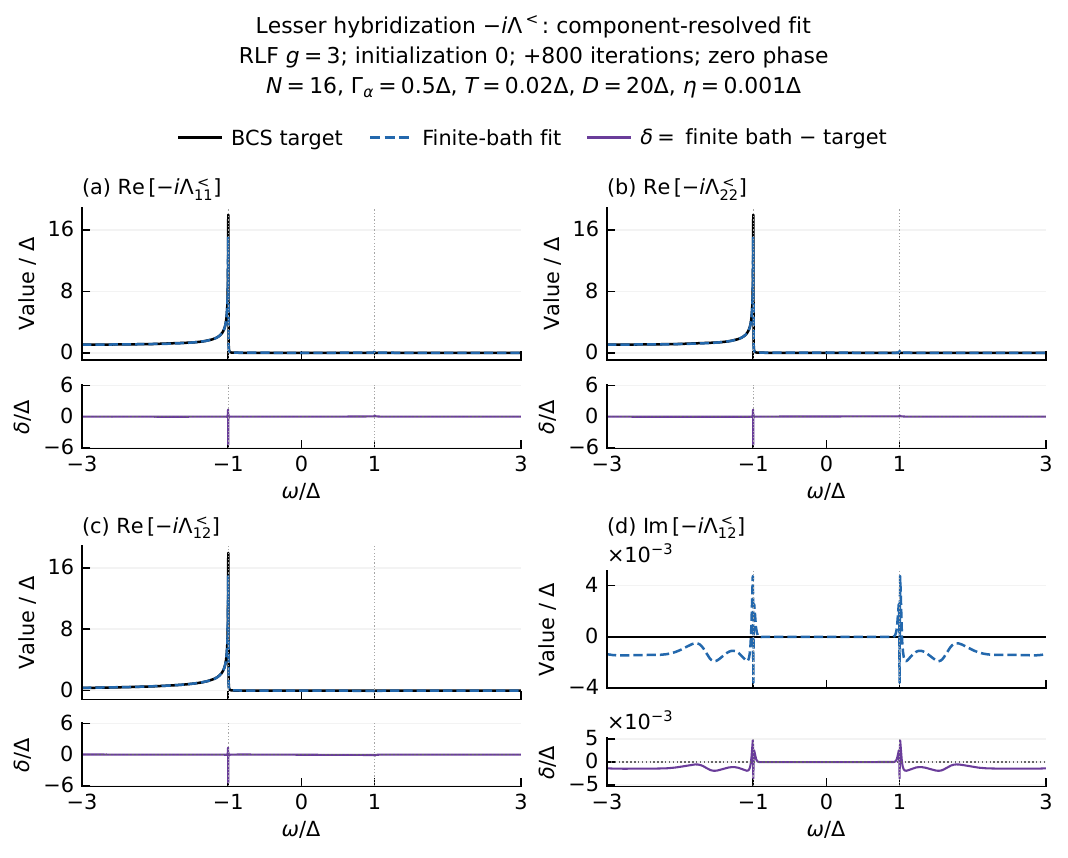}
 \caption{Component-resolved lesser hybridization of the same superconducting RLF $g=3$ bath, initialization 0: $N=16$ per electrode, $\Gamma_\alpha=0.5\Delta$, $T=0.02\Delta$, $D=20\Delta$, $\eta=0.001\Delta$, zero phase. The Hermitian representation $-i\Lambda^<$ contains four independent real components: (a,b) real $11,22$ and (c,d) real/imaginary $12$. Each upper axis compares the continuous BCS target $f_TA_{\tar}$ (black solid) with the finite-bath kernel (blue dashed); its attached lower axis shows that component's signed target residual $\delta=-i(\Lambda^<_\disc-\Lambda^<_\tar)$ (purple), in units $\Delta$. Dotted horizontal and vertical lines mark zero residual and $\pm\Delta$. The imaginary anomalous target vanishes, but the nonzero finite-bath component and its residual are retained. The imaginary diagonal entries of $-i\Lambda^<$ vanish, and anti-Hermiticity gives $\Lambda^<_{21}=-(\Lambda^<_{12})^*$. The full-matrix error on the same 24007 validation nodes is \GThreeLesser\%; multiplication by $-i$ preserves the lesser residual norm. This is a target-fit test, not the internal FDT defect in Fig.~\ref{fig:sfullfdt}.}
 \label{fig:sfulllesser}
\end{figure}

\begin{figure}[tbp]
 \centering\includegraphics[width=\linewidth,height=0.70\textheight,keepaspectratio]{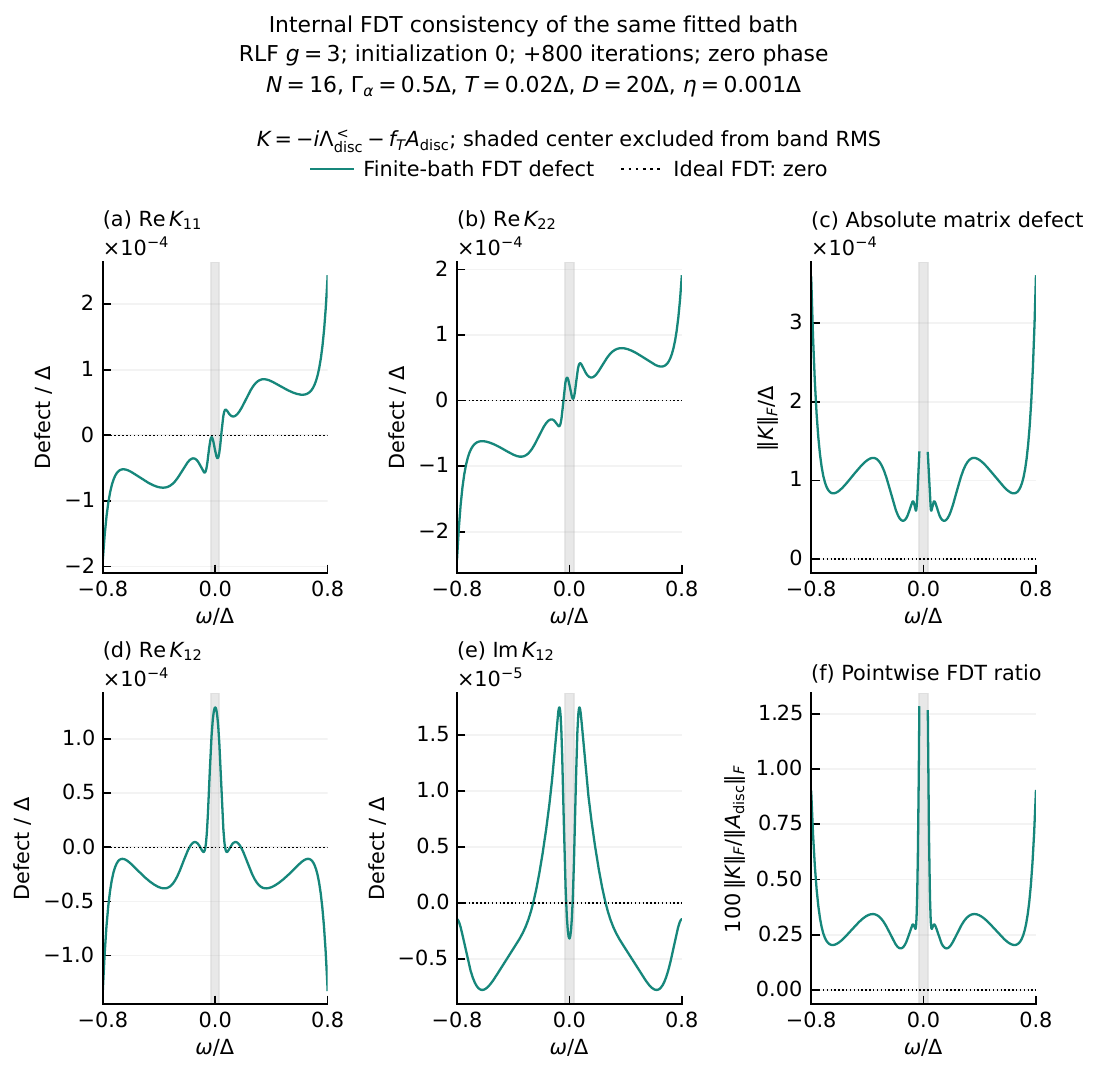}
 \caption{Internal fluctuation--dissipation theorem (FDT) consistency of the same superconducting RLF $g=3$ bath, initialization 0: $N=16$, $\Gamma_\alpha=0.5\Delta$, $T=0.02\Delta$, $D=20\Delta$, $\eta=0.001\Delta$, zero phase. Define $K=-i\Lambda^<_\disc-f_TA_{\disc}$ and $A_{\disc}=i(\Lambda^R_{\disc}-\Lambda^{R\dagger}_{\disc})$. (a,b,d,e) The four independent signed real components of Hermitian $K$ on $[-0.8,0.8]\Delta$: real $11,22$ and real/imaginary $12$. Teal curves are finite-bath defects; horizontal dotted lines denote ideal FDT, zero. (c,f) Absolute full-matrix defect and pointwise normalized defect on the specified band $B=\{0.03\leq|\omega|/\Delta\leq0.8\}$. The shaded center is excluded from these two curves and the band RMS, but retained in the component plots. Panel (f) requires $\|A_{\disc}\|_F>10^{-8}$, with full band coverage here. Absolute and normalized band RMS are $\GThreeAbsFDT\,\Delta$ and \GThreeFDT\%. This validation ratio is not the componentwise training penalty or the lesser target-fit error; all panels use the same fixed bath as Figs.~\ref{fig:sfullr} and \ref{fig:sfulllesser}.}
 \label{fig:sfullfdt}
\end{figure}

Figures~\ref{fig:sfullr} and \ref{fig:sfulllesser} compare every independent retarded and lesser component with its target and show the corresponding signed residuals. Figure~\ref{fig:sfullfdt} instead tests the same bath's internal FDT consistency, using its own spectral matrix. The subgap enlargements in the next subsection resolve structure that is less visible on the full-window scales.

\FloatBarrier
\subsection{Subgap components and regional norms}
\begin{figure}[tbp]
 \centering\includegraphics[width=\linewidth,height=0.70\textheight,keepaspectratio]{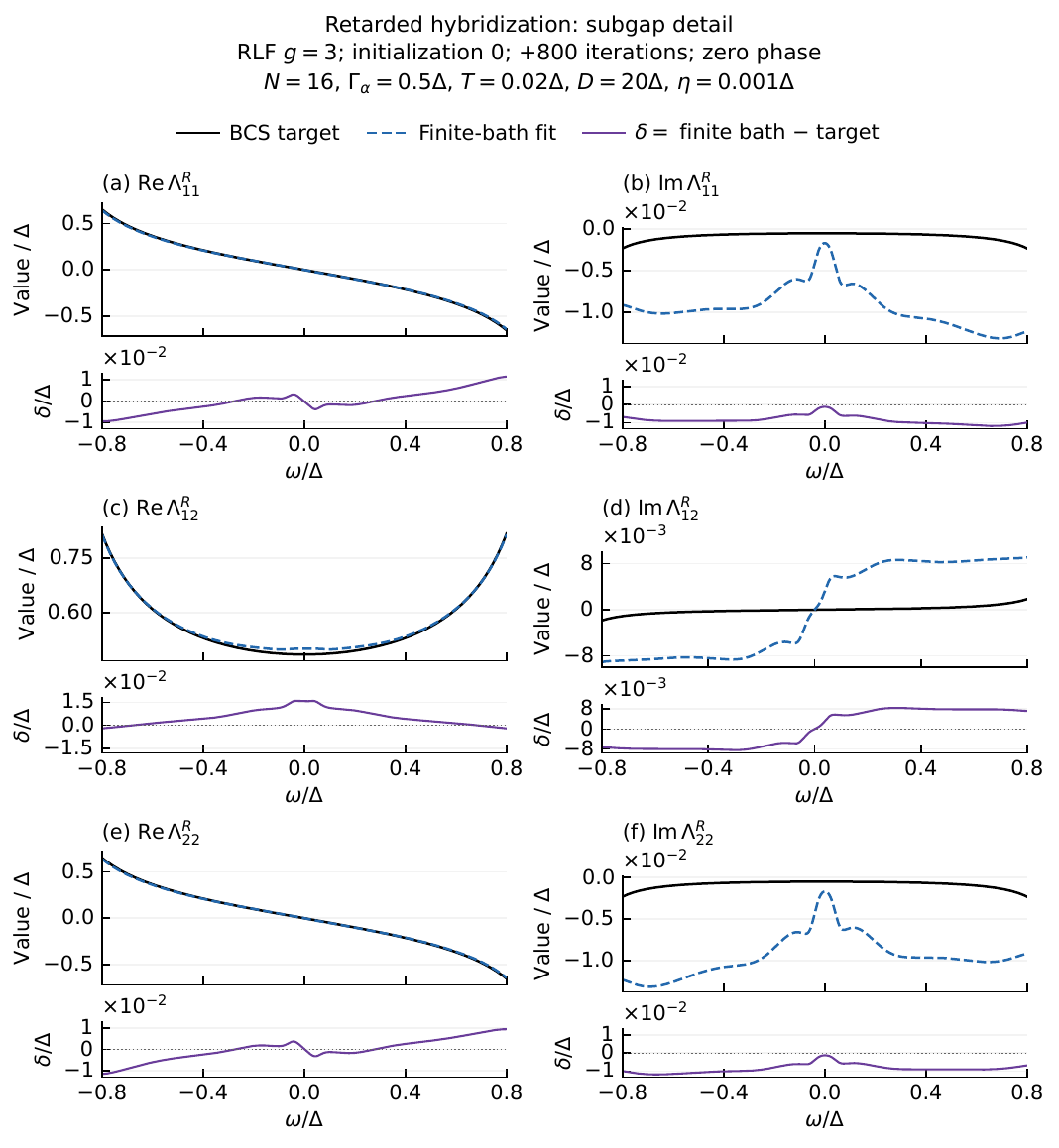}
 \caption{Subgap magnification of all six independent real retarded components for the superconducting RLF $g=3$ bath, initialization 0: $N=16$ per electrode, $\Gamma_\alpha=0.5\Delta$, $T=0.02\Delta$, $D=20\Delta$, $\eta=0.001\Delta$, zero phase. Rows give $11,12,22$; columns give real and imaginary parts. Each lettered panel has a target--fit axis (black solid BCS target; blue dashed finite-bath fit) and an attached signed residual axis (purple, $\delta=\disc-\tar$, dotted zero). Both ordinates have units $\Delta$ and use the same validation nodes within $[-0.8,0.8]\Delta$, with no smoothing or pointwise percentage division. Each residual axis has its own symmetric scale. These magnify Fig.~\ref{fig:sfullr}; complex symmetry determines the dependent $21=12$ entry.}
 \label{fig:sallr}
\end{figure}

\begin{figure}[tbp]
 \centering\includegraphics[width=\linewidth,height=0.70\textheight,keepaspectratio]{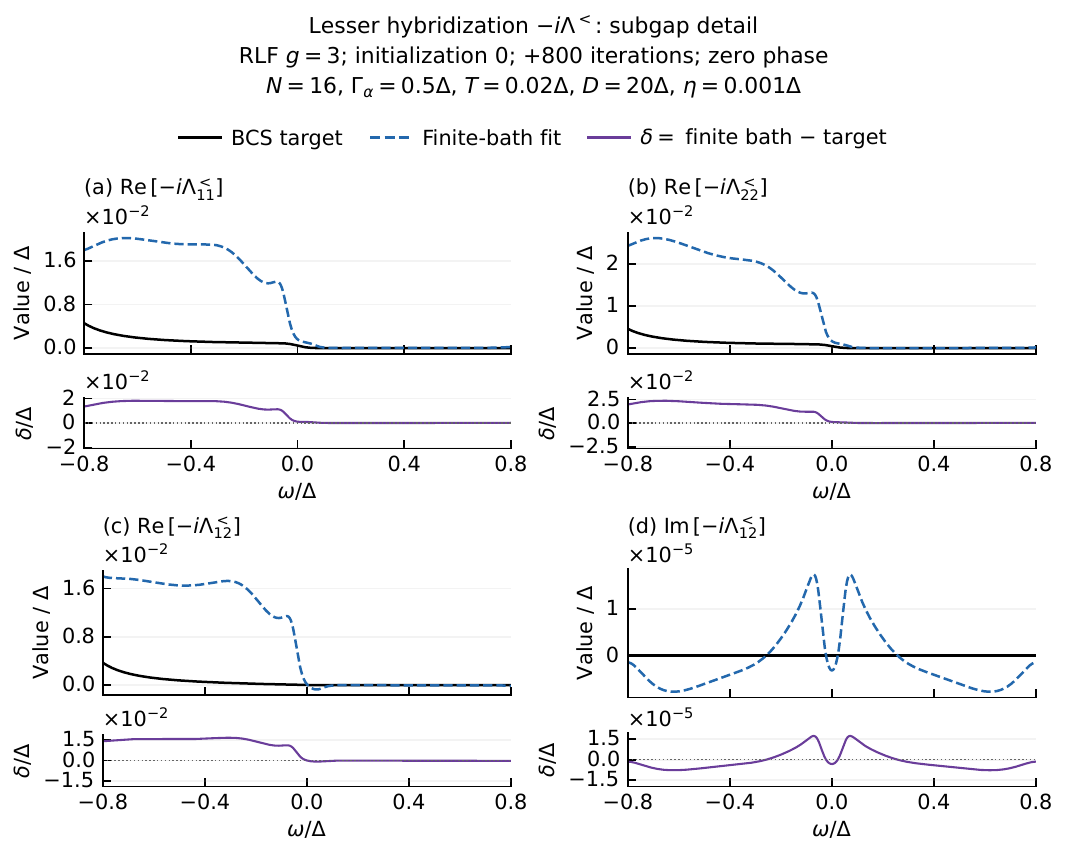}
 \caption{Subgap magnification of all four independent lesser components for the superconducting RLF $g=3$ bath, initialization 0: $N=16$, $\Gamma_\alpha=0.5\Delta$, $T=0.02\Delta$, $D=20\Delta$, $\eta=0.001\Delta$, zero phase. Panels show the real diagonal entries $-i\Lambda^<_{11},-i\Lambda^<_{22}$ and the real/imaginary parts of $-i\Lambda^<_{12}$. The displayed matrix $-i\Lambda^<$ is Hermitian. Each upper axis compares the continuous BCS target $f_TA_{\tar}$ (black solid) and finite-bath fit (blue dashed); its lower axis gives the signed difference of that same component (purple, dotted zero), in units $\Delta$. All validation nodes within $[-0.8,0.8]\Delta$ are retained. The zero imaginary anomalous target is not used as a percentage denominator; its absolute finite-bath defect remains visible. Residual axes are scaled individually and symmetrically. For $-i\Lambda^<$, Hermiticity determines $21=12^*$ and zero imaginary diagonals.}
 \label{fig:sallless}
\end{figure}

For a displayed real component $x$, Tables~\ref{tab:scomponenterrors} and \ref{tab:skernelregions} use fixed regional discrete norms:
\begin{equation}
 r_{x,\mathcal W}=\left[\frac{1}{M_{\mathcal W}}\sum_{\omega_j\in\mathcal W}
 (x_{\disc,j}-x_{\tar,j})^2\right]^{1/2},\qquad
 \epsilon_{x,\mathcal W}=100\frac{\left[\sum_{\omega_j\in\mathcal W}(x_{\disc,j}-x_{\tar,j})^2\right]^{1/2}}
 {\left[\sum_{\omega_j\in\mathcal W}x_{\tar,j}^{\,2}\right]^{1/2}}.
 \label{eq:scomponenterrors}
\end{equation}
For a matrix $X$, the absolute RMS on a region $\mathcal W$ is $[M_{\mathcal W}^{-1}\sum_{\omega_j\in\mathcal W}\|X_j\|_F^2]^{1/2}$, where $M_{\mathcal W}$ is the number of validation nodes. The full-window comparison in main-text Fig.~2 does not imply uniform relative accuracy in the subgap region. On $|\omega|\leq0.8\Delta$, the full complex retarded error is \GThreeSubR\%, whereas the spectral and lesser errors are \GThreeSubSpectral\% and \GThreeSubLesser\%. The lesser residual and target RMS values are $\GThreeAbsLesser\,\Delta$ and $\GThreeTargetLesser\,\Delta$. These are local limitations of the fitted electrode, not errors of the dot spectral function or of the current. The direct transport comparisons establish the current accuracy separately.

These are unweighted summaries on the fixed validation nodes, not continuous integrals or the weighted training loss. Absolute RMS values are in units $\Delta$; percentages use the norm of the same component over the whole indicated interval, not the target at each frequency. 

A relative component error is left undefined when the target RMS is at most $10^{-12}\Delta$, while its absolute RMS is always reported. Small target scales can magnify relative errors, but do not make the residuals negligible. For this bath, the subgap spectral residual RMS is $\GThreeAbsSpectral\,\Delta$, exceeding the target RMS $\GThreeTargetSpectral\,\Delta$. The full retarded norm is dominated by its real parts and does not measure the relative accuracy of its spectral part. 

The extra edge window $0.9\leq|\omega|/\Delta\leq1.1$ is a postprocessing description of the visible edge residuals, not a new training or bath-selection criterion. Its error and the subgap error are not additive percentages, because their denominators differ and the windows do not partition the full interval.

\begin{table}[tbp]
 \centering\small
 \caption{Componentwise errors of the fixed superconducting RLF $g=3$ bath, initialization 0, $N=16$, on the fixed validation grid. The full window is $|\omega|/\Delta\leq3$; the subgap display window is $|\omega|/\Delta\leq0.8$. Absolute residual RMS $r$ is reported in units $\Delta$, and $\epsilon$ is the component's regional relative norm in percent, as defined in Eq.~\eqref{eq:scomponenterrors}. A dash denotes an unresolved or zero target norm, not zero error. All ten independent real functions are retained.}
 \label{tab:scomponenterrors}
 \setlength{\tabcolsep}{5pt}
 \begin{tabular}{lrrrr}
 \toprule Component & \multicolumn{2}{c}{Full window} & \multicolumn{2}{c}{Subgap window}\\
 & $r/\Delta$ & $\epsilon$ (\%) & $r/\Delta$ & $\epsilon$ (\%)\\
 \midrule$\mathrm{Re}\,\Lambda^R_{11}$ & 5.629e-02 & 11.064 & 4.893e-03 & 1.641 \\
$\mathrm{Im}\,\Lambda^R_{11}$ & 5.543e-02 & 7.972 & 8.841e-03 & 961.598 \\
$\mathrm{Re}\,\Lambda^R_{12}$ & 5.559e-02 & 9.569 & 7.372e-03 & 1.293 \\
$\mathrm{Im}\,\Lambda^R_{12}$ & 5.560e-02 & 9.881 & 7.375e-03 & 1242.010 \\
$\mathrm{Re}\,\Lambda^R_{22}$ & 5.629e-02 & 11.064 & 4.893e-03 & 1.641 \\
$\mathrm{Im}\,\Lambda^R_{22}$ & 5.543e-02 & 7.972 & 8.840e-03 & 961.555 \\
$\mathrm{Re}\,[-i\Lambda^<_{11}]$ & 8.087e-02 & 8.225 & 1.121e-02 & 865.610 \\
$\mathrm{Re}\,[-i\Lambda^<_{22}]$ & 8.102e-02 & 8.240 & 1.355e-02 & 1046.234 \\
$\mathrm{Re}\,[-i\Lambda^<_{12}]$ & 8.116e-02 & 10.197 & 1.040e-02 & 1238.717 \\
$\mathrm{Im}\,[-i\Lambda^<_{12}]$ & 1.144e-03 & -- & 6.882e-06 & -- \\\bottomrule
 \end{tabular}
\end{table}

\begin{table}[tbp]
 \centering\small
 \caption{Regional full-$2\times2$ hybridization errors of the same $N=16$, $g=3$, initialization-0 bath. Each percentage is the discrete Frobenius norm of the target residual divided by that of the target within the indicated region, including both $12$ and $21$. The spectral column uses $A=i(\Lambda^R-\Lambda^{R\dagger})$, the electrode hybridization spectrum, not the dot density of states. The node counts describe validation subsets, not bath modes or training counts. The central subgap window here includes zero and differs from the FDT band $B$ defined in Sec.~\ref{sec:sconventions}.}
 \label{tab:skernelregions}
 \begin{tabular}{lrrrr}
 \toprule Region & Nodes & Retarded (\%) & Lesser (\%) & Spectral $A$ (\%)\\
 \midrule$|\omega|/\Delta\leq3$ & 24007 & 9.432 & 9.062 & 8.777 \\
$|\omega|/\Delta\leq0.8$ & 6402 & 2.256 & 1050.266 & 1051.916 \\
$0.9\leq|\omega|/\Delta\leq1.1$ & 1601 & 11.799 & 12.077 & 11.710 \\\bottomrule
 \end{tabular}
\end{table}

For the same representative bath on $B$, the full-matrix RMS values of the lesser residual, lesser target, finite-bath spectrum and target spectrum are $2.336\times10^{-2}\Delta$, $2.220\times10^{-3}\Delta$, $3.586\times10^{-2}\Delta$ and $3.144\times10^{-3}\Delta$, respectively. These use the identical band as the FDT check, rather than the central-inclusive region in Table~\ref{tab:skernelregions}.

The separately displayed internal FDT defect is
\begin{equation}
 K=-i\Lambda^<_{\mathrm{disc}}-f_TA_{\mathrm{disc}},\qquad
 A_{\mathrm{disc}}=i(\Lambda^R_{\mathrm{disc}}-\Lambda^{R\dagger}_{\mathrm{disc}}).
 \label{eq:sdisplayk}
\end{equation}
It uses the finite-bath spectral matrix, not the target one, and differs from the lesser target residual $-i(\Lambda^<_{\mathrm{disc}}-\Lambda^<_{\mathrm{tar}})$. Figure~\ref{fig:sfullfdt} retains all four independent signed components of $K$ on $[-0.8,0.8]\Delta$, including the central interval outside the specified band $B=\{0.03\leq|\omega|/\Delta\leq0.8\}$. Its absolute and normalized matrix curves instead use $B$; the ratio excludes only points with $\|A_{\mathrm{disc}}\|_F\leq10^{-8}$, none within this bath's band. For this $g=3$ bath, the absolute band RMS is $\GThreeAbsFDT\,\Delta$ and the normalized RMS is \GThreeFDT\%. These are validation diagnostics, not the differently normalized componentwise training loss. Since the target obeys $-i\Lambda^<_\tar=f_TA_\tar$, the lesser residual satisfies $-i(\Lambda^<_\disc-\Lambda^<_\tar)=f_T(A_\disc-A_\tar)+K$. A small $K$ therefore need not imply a small target-fit error.

\section{Equilibrium reconstruction and paired current comparisons}
\label{sec:sstatistics}

\subsection{Equilibrium spectral integration}
Diagonalize $H-i\Gamma_{\mathrm{tot}}/2=P\diag(s_j)P^{-1}$, with poles in the lower half-plane. An analytic zero-temperature sea is combined with a decaying finite-temperature correction:
\begin{equation}
 J(s)=\log(-s)-i\pi+
 \int_0^L dx\,f_T(x)\left(\frac{1}{x-s}+\frac{1}{x+s}\right).
 \label{eq:spole}
\end{equation}
With $\mathcal J=P\diag[J(s_j)]P^{-1}$, the covariance is $C=i(\mathcal J-\mathcal J^\dagger)/(2\pi)$. The common real logarithmic cutoff term cancels in the spectral construction. Thus the Lorentzian high-energy tails are not simply cut off at $L$; only the exponentially decaying thermal correction is truncated.

Every phase compares $L=30T$ with tolerance $10^{-9}$ against $L=40T$ with tolerance $10^{-11}$, adding integration waypoints near poles. Covariance eigenvalues, particle--hole symmetry, minimal decay and eigenbasis conditioning are checked. Dark or undamped modes with decay at or below $10^{-12}$ need a separate occupation prescription and are outside the implemented integral.

For the three $g=3$ main-transport baths, the largest two-setting covariance difference is $1.43\times10^{-14}$ and the largest normalized current difference is $7.45\times10^{-15}$. The bath parameters and original steady-state CPRs are identical to those used in the main transport comparison.

\subsection{Signed-current decomposition}
At each phase, the same current operator acts linearly on the covariance, so
\begin{equation}
 I_{\mathrm{ss}}-I_{\mathrm{ref}}=
 (I_{\mathrm{ss}}-I_{\mathrm{rec}})+(I_{\mathrm{rec}}-I_{\mathrm{ref}}).
 \label{eq:scurrentsplit}
\end{equation}
The first term is the current change induced by replacing the finite-bath statistics at fixed full retarded response; the second is the remaining discrepancy after equilibrium reconstruction. These signed terms need not be orthogonal as phase-grid vectors. Their norms therefore cannot be subtracted to obtain an independently additive statistical-error percentage. A finite-bath CPR sign reversal is not evidence for a physical $U=0$ phase transition. No corresponding driven statistical replacement is tested here, so a small MAR error is not identified as a purely spectral result.

\subsection{Displayed pairs and numerical checks}
Table~\ref{tab:spairs} records all three principal $N=16$ pairs and the $N=32$ pair. The $N=32$ original stationary residuals and current imbalances are below $10^{-14}$; the maximum particle--hole violations are $2.12\times10^{-12}$ for RL and $7.57\times10^{-13}$ for RLF. The reconstructed current's two-setting difference is below $2\times10^{-13}$ of the reference peak. All covariances pass the recorded eigenvalue and stability checks.

\begin{table}[htbp]
\centering
\caption{Shared-start statistical controls. CPR and MAR errors are relative curve norms (\%). Reconstruction retains the complete retarded response and is used only for the equilibrium diagnostic. Each original MAR curve uses its fitted gain/loss matrices.}
\label{tab:spairs}
\begin{tabular}{rrlrrr}
\toprule $N$ & Objective & $s$ & Original CPR & Reconstructed CPR & MAR\\\midrule
16 & RL & 0 & 80.171 & 0.0400 & 0.663 \\
16 & RLF & 0 & 2.297 & 1.7208 & 1.837 \\
16 & RL & 1 & 70.478 & 0.0486 & 0.731 \\
16 & RLF & 1 & 1.376 & 0.4574 & 1.354 \\
16 & RL & 2 & 72.065 & 0.0406 & 0.705 \\
16 & RLF & 2 & 2.403 & 1.6885 & 1.875 \\
32 & RL & 4 & 59.326 & 0.0459 & 1.052 \\
32 & RLF & 4 & 1.684 & 0.7307 & 0.472 \\\bottomrule
\end{tabular}
\end{table}

\begin{figure}[tbp]
\centering\includegraphics[width=\linewidth,height=0.70\textheight,keepaspectratio]{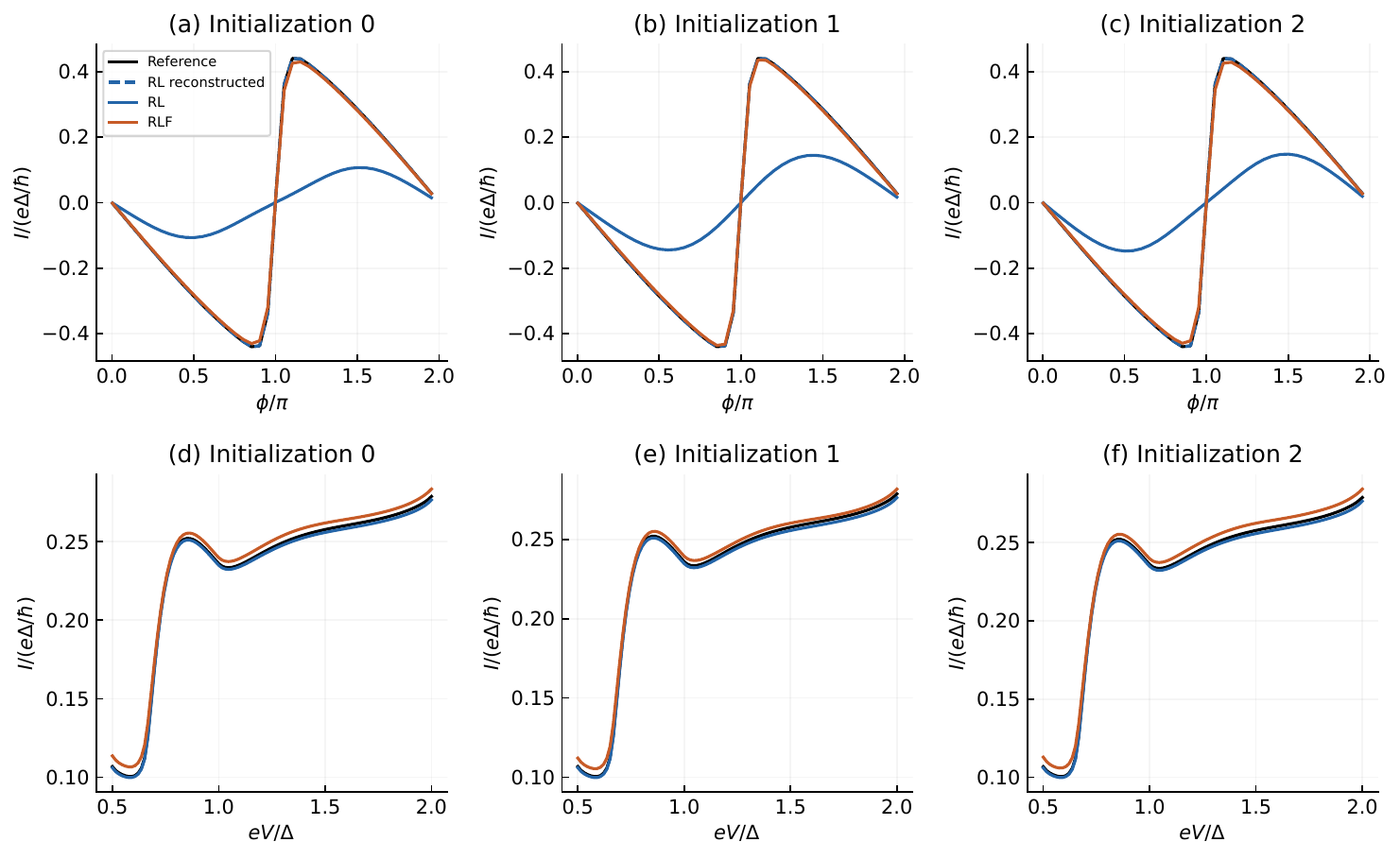}
\caption{All three principal $N=16$, $g=3$ pairs. Columns identify shared starts 0--2. Upper panels compare original RL/RLF stationary currents and RL fixed-response reconstructions with the matched equilibrium reference. Lower panels compare the same original baths' MAR averages with Floquet NEGF. The reconstruction is not used for MAR. The physical parameters are those of Table~\ref{tab:sparameters}.}
\label{fig:spairedcurrents}
\end{figure}

All six principal $N=16$ baths also received a separate additional 800-iteration stage. RL CPR errors remain 74.42--80.98\%, while RLF gives 0.707--1.726\%; the corresponding MAR ranges are 0.642--0.734\% and 0.827--1.326\%. These additional-budget results support persistence of the statistical discrepancy in the tested RL fits. They do not establish a global optimum or lower bound. The main transport figures use the endpoints of the first 800-iteration extension.

\section{Propagation and continuum references}
\label{sec:stime}
\subsection{Propagation and charge endpoints}
The standard-window curves use fourth-order Runge--Kutta (RK4) propagation, $t_s=225$, normally $dt=0.04$, no upper-time cap, and averaging for exactly $6\times2\pi/V=12T_J$. The initial covariance is $f_T[H(0)]$. The last step is shortened to the averaging endpoint. Sampled currents are averaged by the trapezoidal rule. Longer waits and halved steps use the same fitted matrices and initial state.

For each selected bath, the step is checked against the RK4 stability polynomial at phases $0,\pi/2,\pi$ before full propagation. Controls at standard-grid voltage indices 1,50,100 compare $(225,0.04)$ with $(450,0.04)$ and $(450,0.02)$. The selected $N=8$ RL example instead requires $dt=0.0025$; its longer-wait controls use steps 0.0025 and 0.00125. The criterion is a maximum current change below 0.2\% of the matched reference curve peak. Stationary and propagated covariance eigenvalues, Nambu symmetry, current continuity and the endpoint charge balance are checked separately. Sampling static stability is a preliminary check; the propagated controls determine numerical acceptance.

The absolute numerical charge-balance residual is
\begin{equation}
 \epsilon_{\mathrm{bal}}=\left|(\overline I_L-\overline I_R)-\frac{n_d(t_1)-n_d(t_0)}{t_1-t_0}\right|.
 \label{eq:sbal}
\end{equation}
A finite endpoint charge difference is retained. Consequently, $|\overline I_L-\overline I_R|$ alone is not an integration-error estimate. The detuning test in Sec.~\ref{sec:sdetuning} includes a full-curve step refinement and a current-quadrature diagnostic. Selected-voltage controls do not bound arbitrary transient-waveform errors.

\subsection{Finite-bandwidth equilibrium and Floquet references}
For equal couplings, let $\omega_n=(2n+1)\pi T>0$, $u_n=\omega_n+\eta$, $s_n=\sqrt{u_n^2+\Delta^2}$ and $\Gamma=\Gamma_L+\Gamma_R$. The matched electrode kernel gives
\begin{align}
 g_n&=\frac{2\Gamma}{\pi s_n}\arctan(D/s_n),\label{eq:sbandwidth}\\
 I(\phi;\eta)&=-2T\Delta^2\sin\phi\sum_{n\geq0}
 \frac{g_n^2}{(\omega_n+g_nu_n)^2+\epsilon_d^2+g_n^2\Delta^2\cos^2(\phi/2)}.
 \label{eq:smatchedcpr}
\end{align}
The bare-dot term is $\omega_n$, not $u_n$. The analytic phase derivative avoids an internal finite-difference phase grid. The numerical sum uses 30000 positive frequencies with cutoff checks. An independent real-axis current integration using the analytic finite-band kernel, including tails, agrees on the 40 observation phases to relative $6.95\times10^{-14}$. Its quadrature estimates are retained separately from this observed agreement.

The ideal-electrode ($\eta=0$) CPR and matched ($\eta=0.001\Delta$) CPR differ by 0.3716\% in relative curve norm and 0.5234\% in sampled maximum. A zero-$\eta$ Matsubara calculation with a numerical phase derivative differs from the analytic zero-$\eta$ result by 0.01267\%. These three numerical prescriptions are distinct. The main text uses the matched-$\eta$ result.

The fitting target itself was constructed with 40001 normal-state integration points. A doubled-grid check of the retarded kernel at 400 midpoints in $[-3,3]\Delta$ changes its full-window norm by 0.06444\%, its edge subset $0.9\leq|\omega|/\Delta\leq1.3$ by 0.001325\%, and its subgap subset $|\omega|<0.9\Delta$ by relative $7.59\times10^{-12}$. The analytic expression is additionally verified against direct normal-state integration at selected frequencies. This checks target quadrature at the specified frequencies, not a pointwise bound over every fitting window.

At each voltage, the Floquet calculation uses
\begin{equation}
 N_F=\min[18,\lceil2\Delta/V\rceil+6],\qquad
 W_F=\max[9\Delta,\Delta+N_FV+2\Delta].
 \label{eq:sfloquet}
\end{equation}
The integration grid has $\lceil2W_F/d\omega\rceil+1$ points, increased by one if needed to make it odd. Principal refinement compares $d\omega=0.002$ with 0.001. Seven main-grid indices, 1, 12, 26, 34, 66, 87 and 100, also increase $N_F$ by two on the coarse energy grid. The Floquet integration half-width $W_F$, physical half-bandwidth $D$ and finite-bath fitting half-window $W$ are distinct quantities.

The main Floquet reference uses the analytic electrode kernel and its equilibrium lesser component $\Lambda^<=f_T(\Lambda^A-\Lambda^R)$ at $\eta=0.001\Delta$. The principal reference directly evaluates every node before trapezoidal integration, including nodes at the gap and finite-band edges. The positive electrode regularization is retained in these evaluations.

For the 100-node principal reference, fine/coarse current differences are \FloquetGridCurrentChange\% in curve norm, with maximum point-relative difference \FloquetGridMaxPointChange\%. Seven sideband checks differ by at most relative $\FloquetSidebandRelative$; current-conservation residual is at most $\FloquetConservationAbsolute$. Energy refinement changes the discrete derivative by \FloquetGridGradientChange\%, illustrating its greater sensitivity.

All finite-bath comparisons use this analytic finite-$\eta$ kernel with direct edge evaluation, the stated bandwidth and the thermal distribution. This common prescription keeps the physical target fixed across the numerical tests.

The local peak comparisons in Sec.~\ref{sec:sgthreepeaks} use shared voltage grids, the same discrete derivative for both solvers, and separate propagation and reference controls. Polynomial derivatives and interpolated peak positions are not used. The 100-voltage current comparisons retain their own grid and voltage range.

\section{Representative periodic current}
\label{sec:stimewave}
The time trace uses the unchanged principal bath $N=16$, $g=3$, RLF initialization 0, at $eV/\Delta=0.5$ and $\epsilon_d=0$. This voltage is the first standard-window node and was fixed before inspecting the waveform. Propagation starts from $C(0)=f_T[H(0)]$, with the same tunneling phases and current convention as the standard-window MAR calculation. We record both bond currents and the dot occupation.

Three complete propagations use $(t_s,dt)=(225,0.04),(450,0.04),(450,0.02)$, followed by 12 Josephson periods. The first reproduces the standard-window MAR mean at this voltage within $6.3\times10^{-14}e\Delta/\hbar$ and both saved endpoint covariances within $3.4\times10^{-14}$ in maximum-element norm. The largest integrated charge-balance residual is $2.3\times10^{-9}e\Delta/\hbar$; covariance eigenvalues remain physical at the checked endpoints. The final $dt=0.02$ trace supplies the main panel.

For waveform comparisons, the last available pair of complete Josephson periods is aligned to an integer multiple of $T_J=\pi/V$ and linearly sampled on 1001 common phase points. The maximum change from extending the wait is \WaveWaitChange\% of the fine-trace peak, and that from halving the step is \WaveStepChange\%. Neighboring periods differ by at most \WaveCycleChange\%. The mean-current changes normalized by the continuum curve peak are $3.59\times10^{-7}$ and $8.44\times10^{-8}$. These checks assess numerical finite-bath propagation. The matched Floquet comparison is of the DC component; instantaneous continuum-current harmonics have not been benchmarked here.

The fine-protocol finite-bath mean is $\WaveMean\,e\Delta/\hbar$, compared with $\WaveReferenceMean\,e\Delta/\hbar$ for the matched Floquet reference. The 6.37\% pointwise difference quoted in the main text uses these unrounded values.

\begin{figure}[tbp]
\centering\includegraphics[width=\linewidth,height=0.70\textheight,keepaspectratio]{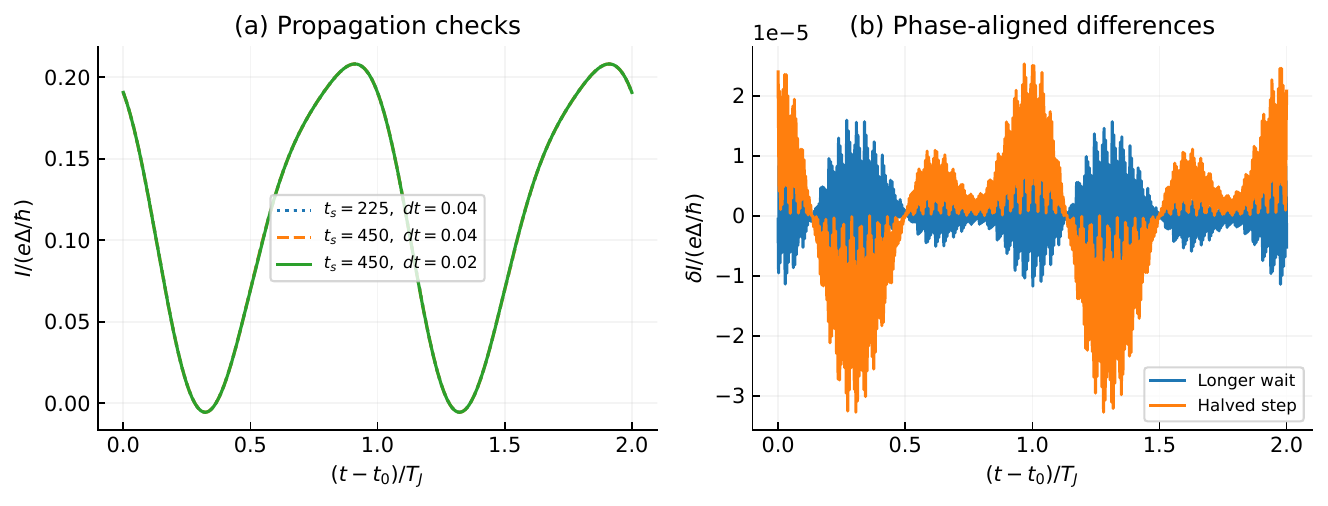}
\caption{Numerical checks for the principal-bath waveform at $eV/\Delta=0.5$. (a) Phase-aligned late-period currents at three waiting-time/step settings. (b) Their differences, using the same current convention. These are numerical refinement comparisons of one finite bath.}
\label{fig:stimechecks}
\end{figure}

\section{Local MAR peaks and numerical refinement}
\label{sec:sgthreepeaks}
\subsection{Three RLF baths at \texorpdfstring{$g=3$}{g=3}}
The peak comparison uses all three RLF baths from the subgap-weight scan at $g=3$, with initialization labels $s=0,1,2$. All use $N=16$, $N_\omega=600$, $W=3\Delta$, $g=3$, $w_<=1$ and FDT penalty coefficients 20, following the four fitting stages and 800 added iterations. The junction remains $U=\epsilon_d=0$, $\Gamma_\alpha=0.5\Delta$, $T=0.02\Delta$, $D=20\Delta$, $\eta=0.001\Delta$. The joint-current accuracy found in the subgap-weight scan motivated the peak test at $g=3$, using all three fitted baths without further optimization.

The local voltage windows are $[0.62,0.74]$, $[0.37,0.43]$ and $[0.280,0.295]$ in $eV/\Delta$, with 97, 49 and 49 nodes, respectively. Waits are 225, 225 and 1800 in $\hbar/\Delta$, followed by $6\times2\pi/V$, or 12 Josephson periods, of averaging at $dt=0.04\hbar/\Delta$. Both solvers use the same true voltage nodes and the same MATLAB \texttt{gradient} central-secant convention; endpoints are excluded when identifying maxima. There is no smoothing, spline differentiation or subgrid interpolation. The local Floquet reference is the independently checked analytic-kernel, matched-$D,\eta$ calculation described above.

\begin{table}[tbp]
 \centering\small
 \caption{All nine $g=3$ peak comparisons. $s$ labels initialization; $n$ is the MAR order. Finite-bath and Floquet positions are sampled maxima in $eV/\Delta$. Signed relative peak-height deviations are $100(G_{\disc}^{\max}-G_{\mathrm F}^{\max})/G_{\mathrm F}^{\max}$; all are suppressions. The last column is the current-curve relative $L_2$ error within that order's local window, not the 100-voltage MAR norm on $0.5\leq eV/\Delta\leq2$.}
 \label{tab:sgthreepeaks}
 \setlength{\tabcolsep}{5pt}
 \begin{tabular}{rrrrrr}
 \toprule $s$ & $n$ & $eV_{\disc}^{\max}/\Delta$ & $eV_{\mathrm F}^{\max}/\Delta$ & \shortstack{Signed height\\deviation (\%)} & \shortstack{Local current\\error (\%)}\\
 \midrule0 & 3 & 0.6812500 & 0.6812500 & -11.269 & 3.817 \\
0 & 5 & 0.4025000 & 0.4025000 & -15.312 & 9.342 \\
0 & 7 & 0.2865625 & 0.2862500 & -24.707 & 21.098 \\
1 & 3 & 0.6800000 & 0.6812500 & -8.877 & 3.455 \\
1 & 5 & 0.4025000 & 0.4025000 & -13.817 & 8.355 \\
1 & 7 & 0.2865625 & 0.2862500 & -21.745 & 16.825 \\
2 & 3 & 0.6812500 & 0.6812500 & -11.001 & 3.598 \\
2 & 5 & 0.4025000 & 0.4025000 & -15.712 & 8.820 \\
2 & 7 & 0.2865625 & 0.2862500 & -25.537 & 20.319 \\\bottomrule
 \end{tabular}
\end{table}

The Floquet peak positions are 0.68125, 0.4025 and 0.28625, with heights 1.455746, 2.751910 and 3.581733 in $e^2/\hbar$. The corresponding finite-bath height-error ranges are \GThreePeakThreeRange\%, \GThreePeakFiveRange\% and \GThreePeakSevenRange\%. The fifth-order sampled positions coincide; all seventh-order finite-bath maxima are one finest-grid step above the reference. Such coincidences and shifts describe grid-resolved extrema, not exact continuous positions. The local-current errors rise to \GThreeLocalSevenRange\% near $n=7$, so the 1.35--1.88\% MAR-current range on $0.5\leq eV/\Delta\leq2$ cannot be extended to these low voltages.

\begin{figure}[tbp]
 \centering\includegraphics[width=\linewidth,height=0.70\textheight,keepaspectratio]{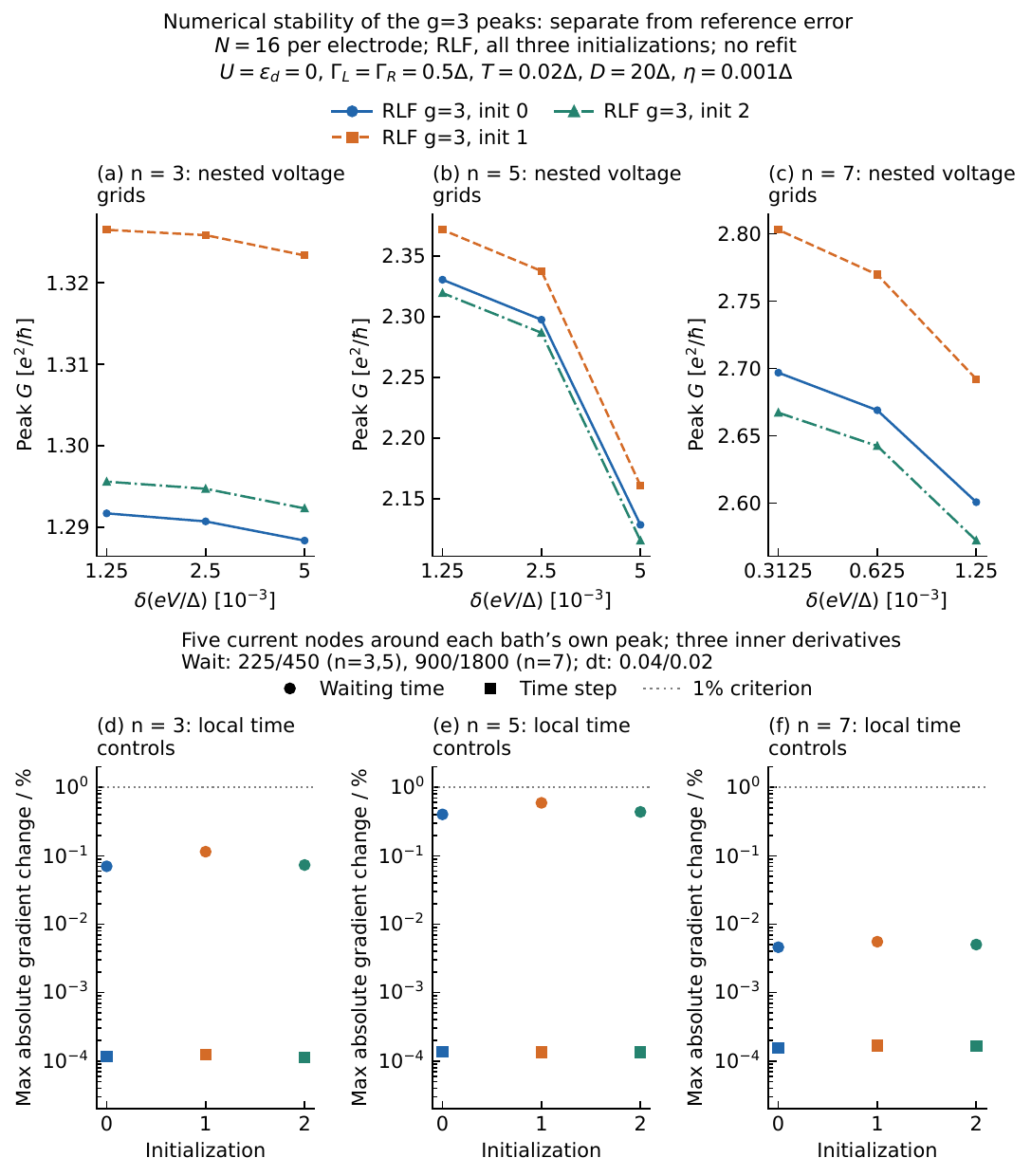}
 \caption{Local numerical checks for all three $g=3$ RLF baths, separate from their finite-bath--Floquet differences. The model is stated above the panels; colors identify the same three initializations as the main peak figure. (a--c) Peak heights on nested voltage grids with strides 4, 2 and 1 extracted from each fixed-wait current window; all maxima are interior. Curves connect discrete refinements, not fitted extrapolations. (d--f) Maximum absolute change over three inner conductance nodes constructed from five current nodes around each bath's own peak. Circles compare waits 225/450 for $n=3,5$ and 900/1800 for $n=7$; squares compare $dt=0.04/0.02$ at the longer wait. Differences are normalized to the longer-wait or smaller-step local peak. The dotted line marks the 1\% local criterion. Both conductances use the same central-secant rule.}
 \label{fig:sgthreecontrols}
\end{figure}

A preliminary five-node seventh-order check compares waits 900/1800, with at most 0.01027\% change in its inner gradients. Controls centered on each subsequently resolved peak are then evaluated separately. Their largest waiting-time changes are 0.54447\% for the local peak and 0.59539\% for the maximum inner gradient; the largest time-step change is 0.00016650\% for either measure. Final voltage refinement changes finite-bath peaks by 0.04925--1.43394\%. Every bath/order pair passes the preassigned 2\% voltage criterion and 1\% peak and maximum-gradient time criteria. Retained finite-bath points also pass the charge-balance and particle--hole tolerances of $10^{-6}$ and $10^{-7}$. Finite-setting differences test numerical stability, not a rigorous total-error bound or convergence to the continuum bath-size limit.

With the three fitted baths and Floquet references supplied, the $g=3$ peak calculations and controls took approximately 75 min using six independent single-thread MATLAB processes. Summed solver durations were 7.23 h; these are task elapsed times, excluding bath fitting and reference generation. Refined peaks at $g=30$ were not evaluated.

\subsection{Local continuum-reference refinement}
Every local reference uses the analytic finite-bandwidth kernel with direct evaluation at gap and band edges. The starting Floquet cutoffs follow Eq.~\eqref{eq:sfloquet}. Energy spacings are refined from 0.002 to 0.001 for $n=3,5$, and from 0.001 to 0.0005 for the final $n=7$ window. Five current nodes near each reference peak additionally test two more sidebands at fixed energy window and an energy-window increase of $3\Delta$ at fixed sideband cutoff. The third- and fifth-order reference controls also test spacing 0.0005 locally.

All reference peaks pass the 1\% energy and 2\% voltage-refinement criteria. The final seventh-order reference peak changes by 0.000737\% under energy refinement and by 1.405\% under the last voltage refinement. Current changes under additional local reference controls remain below 0.2\%. Voltage and energy refinement concern different discretizations and are retained separately.

For each finite bath, five true current nodes are centered on its own resolved peak. The three inner gradients compare waits 225/450 for $n=3,5$ and 900/1800 for $n=7$. The time step is halved from 0.04 to 0.02 at the longer wait. The inner-gradient comparison uses the maximum absolute change normalized by the longer-wait or smaller-step peak. No interpolated maximum enters these checks.

The local peak windows use distinct voltage ranges and waiting protocols from the 100-node standard MAR curve. Their current errors and numerical refinements are therefore reported separately.

\section{Fixed-bath reuse at four nonzero dot levels}
\label{sec:sdetuning}

\subsection{Unchanged electrode and matched references}
The RLF bath with $g=3$, $N=16$ per electrode and initialization 0 is reused at $\epsilon_d/\Delta=-0.5,+0.5,-0.25,+0.75$. Its bath Hamiltonian, dot couplings and both gain/loss matrices are unchanged; only the dot level changes. Electrode parameters remain $\Gamma_L=\Gamma_R=0.5\Delta$, $T=0.02\Delta$, $D=20\Delta$ and $\eta=0.001\Delta$, with $U=0$. The opposite levels are calculated independently, rather than obtained by reflecting one finite-bath curve.

The equilibrium reference uses Eq.~\eqref{eq:smatchedcpr} on the same 40 phases as the finite-bath steady-state CPR. Matsubara-cutoff and independent matrix-form checks satisfy relative criteria $10^{-9}$ and $10^{-6}$, respectively. All four covariances satisfy the stationary, positivity and Nambu-symmetry checks. The driven reference uses the analytic finite-bandwidth electrode kernel at the same 100 voltages in $[0.5,2]\Delta/e$. Both energy grids and seven increased-sideband controls are recalculated for each level, using Eq.~\eqref{eq:sfloquet} and keeping $W_F$ fixed in the sideband comparison.

\subsection{Full-curve accuracy and propagation refinement}
The main detuning results use $(t_s,dt)=(450,0.02)$. The coarser protocols $(225,0.04)$ and $(450,0.04)$ are retained as full-curve controls, with the same initial state and averaging duration $12\pi/V=12T_J$ throughout. Table~\ref{tab:sdetuningaccuracy} reports all three curve errors separately. The finer protocol is used for every detuning because all its points satisfy the charge-balance criterion, not because it minimizes the transport error. Conductances use centered secants and one-sided endpoint differences on identical voltage nodes for both solvers, without interpolation.

\begin{table}[tbp]
 \centering\small
 \caption{Fixed-bath detuning errors (\%). CPR uses the original zero-bias stationary Lindblad covariance. CPR and MAR-current curve errors are $\|I-I_{\mathrm{ref}}\|_2/\|I_{\mathrm{ref}}\|_2$; conductance uses the corresponding norm. The critical-current column compares sampled maxima: $|\Icgrid-\Icgrid^{\mathrm{ref}}|/\Icgrid^{\mathrm{ref}}$, where $\Icgrid=\max_j|I(\phi_j)|$. MAR headings give $(t_s,dt)$; conductance uses the main detuning protocol $(450,0.02)$. These curve norms and the sampled critical-current error are distinct from local MAR peak-height errors.}
 \label{tab:sdetuningaccuracy}
 \begin{tabular}{rrrrrrr}
 \toprule
 $\epsilon_d/\Delta$ & \shortstack{CPR\\error} & \shortstack{$\Icgrid$\\error} & \multicolumn{3}{c}{MAR-current error} & \shortstack{Conductance\\error}\\
 & & & $(225,.04)$ & $(450,.04)$ & $(450,.02)$ & $(450,.02)$\\
 \midrule
 -0.50 & 0.525 & 0.105 & 1.174 & 1.171 & 1.171 & 6.950 \\
+0.50 & 0.456 & 0.148 & 1.742 & 1.740 & 1.740 & 6.567 \\
-0.25 & 0.802 & 0.378 & 1.668 & 1.667 & 1.667 & 6.777 \\
+0.75 & 0.823 & 0.776 & 0.992 & 0.990 & 0.990 & 4.346 \\
 \bottomrule
 \end{tabular}
\end{table}

\begin{table}[tbp]
 \centering\small
 \caption{Complete-curve numerical controls for the four detunings. Wait and step changes are maximum absolute current differences divided by the matched reference peak, in percent. Energy refinement is the Floquet fine/coarse relative curve norm, in percent. The final column counts charge-balance failures among 100 points at each of the three propagation protocols, in the order of Table~\ref{tab:sdetuningaccuracy}.}
 \label{tab:sdetuningcontrols}
 \begin{tabular}{rrrrc}
 \toprule $\epsilon_d/\Delta$ & Wait / \% & Step / \% & Energy / \% & Balance failures\\
 \midrule
 -0.50 & 0.02504 & 0.0000834 & 0.0002275 & 0/0/0 \\
+0.50 & 0.02532 & 0.0000819 & 0.0002275 & 0/0/0 \\
-0.25 & 0.01978 & 0.0001089 & 0.0002906 & 0/0/0 \\
+0.75 & 0.03261 & 0.0000556 & 0.0002120 & 5/3/0 \\
 \bottomrule
 \end{tabular}
\end{table}

All current-refinement and sideband comparisons satisfy their preassigned 0.2\% criteria. The maximum Floquet energy-grid point change is 0.001920\% of the reference peak. Extending the finite-bath wait changes the current by at most 0.032611\% on the same scale; halving $dt$ changes it by at most 0.000109\%. The largest conductance changes under these two controls are 0.55910\% and 0.000869\% of the reference peak conductance, respectively. These comparisons assess numerical sensitivity at the stated parameters, not a total reference-error bound.

\begin{figure}[tbp]
 \centering\includegraphics[width=\linewidth,height=0.70\textheight,keepaspectratio]{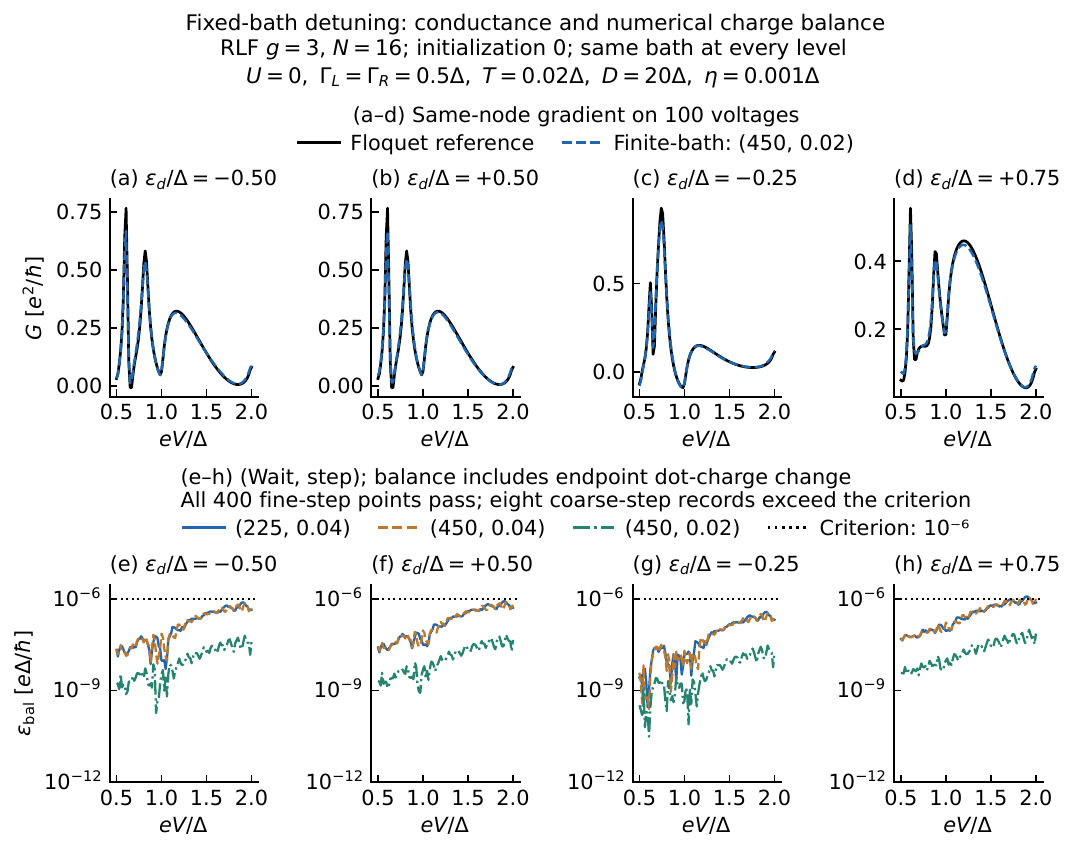}
 \caption{Conductance and charge-balance controls for the same fixed $g=3$, $N=16$ RLF bath at four dot levels. Columns give $\epsilon_d/\Delta$; $U=0$, $\Gamma_L=\Gamma_R=0.5\Delta$, $T=0.02\Delta$, $D=20\Delta$, $\eta=0.001\Delta$. (a--d) Fine-protocol $(450,0.02)$ conductance and matched Floquet reference from identical 100-node gradients. (e--h) Numerical charge-balance residual $\epsilon_{\mathrm{bal}}$ for all three propagation protocols, with the $10^{-6}$ criterion. Both the endpoint dot-charge rate and the left/right-current difference enter this residual. Eight coarse-step records exceed the criterion at $+0.75\Delta$; all finer-step points pass.}
 \label{fig:sdetuningchecks}
\end{figure}

\subsection{Charge balance and current-integration consistency}
For this convention, the numerical balance residual is
\begin{equation}
 \epsilon_{\mathrm{bal}}=\left|(\overline I_L-\overline I_R)
 -\frac{n_d(t_1)-n_d(t_0)}{t_1-t_0}\right|.
 \label{eq:sdetuningbalance}
\end{equation}
A nonzero endpoint charge change need not be a numerical violation. Eight records at $\epsilon_d=0.75\Delta$ exceed $\epsilon_{\mathrm{bal}}\leq10^{-6}$: five at $(225,0.04)$ and three at $(450,0.04)$, with maxima $1.2132\times10^{-6}$ and $1.1683\times10^{-6}$. All 400 points at $(450,0.02)$ pass, with maximum $9.868\times10^{-8}$ over the four levels. Positivity and Nambu-symmetry checks pass at every protocol.

The reported transport calculation propagates the covariance by fourth-order Runge--Kutta (RK4) but averages sampled currents by the trapezoidal rule. A diagnostic integrates currents from the same RK4 stage states, without altering the propagated covariance. Table~\ref{tab:sdetuningquadrature} compares both integrations at $\epsilon_d/\Delta=0.75$, $eV/\Delta=2$, $t_s=450$. Stage-consistent integration reduces the balance residual to roundoff; decreasing $dt$ also reduces the trapezoidal residual. This identifies an integration-consistency contribution to the coarse-step limit. Machine-precision balance alone does not imply a physically exact current.

\begin{table}[tbp]
 \centering\small
 \caption{Current quadrature on identical propagated trajectories at $\epsilon_d/\Delta=0.75$, $eV/\Delta=2$, $t_s=450$. Currents and balance residuals use $e\Delta/\hbar$. Trapezoid is the averaging rule used for the reported transport curves; the RK4-stage diagnostic changes only the current integration.}
 \label{tab:sdetuningquadrature}
 \begin{tabular}{rrrrr}
 \toprule $dt$ & \multicolumn{2}{c}{Current} & \multicolumn{2}{c}{$\epsilon_{\mathrm{bal}}$}\\
 & Trapezoid & RK4 stages & Trapezoid & RK4 stages\\\midrule
 0.04 & 0.3994690820 & 0.3994688298 & $1.011\times10^{-6}$ & $8.076\times10^{-17}$ \\
0.02 & 0.3994688600 & 0.3994688530 & $7.392\times10^{-8}$ & $1.901\times10^{-16}$ \\
0.01 & 0.3994688552 & 0.3994688547 & $4.265\times10^{-9}$ & $1.324\times10^{-16}$ \\
 \bottomrule
 \end{tabular}
\end{table}

The continuous MAR reference agrees between $\epsilon_d=\pm0.5\Delta$ to relative $9.4\times10^{-17}$, whereas the fine-protocol finite-bath curves differ by 0.7012\%, using $\|I(-0.5\Delta)-I(+0.5\Delta)\|_2/\|I(+0.5\Delta)\|_2$. This residual asymmetry belongs to the finite approximation. The four-level, one-bath test supports reuse at fixed electrode conditions; it does not establish uniform accuracy over a continuous detuning interval or resolve the detuned fifth- and seventh-order peaks below the tested voltage window.

\FloatBarrier
\bibliography{references}